\documentclass[journal]{new-aiaa}
\usepackage{amsmath}
\usepackage[version=4]{mhchem}
\hypersetup{
  colorlinks=true,
  linkcolor=blue,
  citecolor=blue,
  urlcolor=blue
}
\usepackage{graphicx}
\usepackage{subcaption}
\usepackage{multirow}
\usepackage{tikz}
\usetikzlibrary{arrows.meta}
\title{Efficient DSMC simulation of weakly ionized hypersonic air flow}
\author{Hong Deng, Lei Wu}
\affil{Department of Mechanics and Aerospace Engineering, Southern University of Science and Technology, Shenzhen, 518055, China}

\begin{document}
\maketitle

\begin{abstract}
This study enhances the efficiency of direct simulation Monte Carlo (DSMC) for weakly ionized hypersonic air flows by removing cell-size limitations and accelerating steady-state convergence through coupling DSMC with a macroscopic synthetic equation. Constructed under the ambipolar approximation, this single-temperature, single-velocity macroscopic model incorporates rarefaction effects extracted from DSMC simulations of chemically reacting 11-species air. During steady-state relaxation, the Navier–Stokes-type constitutive relations in  the synthetic equation not only enable global flow-information exchange to speed up convergence, but also provide asymptotic preservation, lifting the constraint that the cell size must be smaller than the local mean free path. 
Numerical results for hypersonic flows past a cylinder, a sphere, and the X-38 vehicle demonstrate the accuracy and efficiency of the present method. For the cylinder, the speedup rises from 8.5 to 18.3 as $Kn$ decreases from 0.1 to 0.04 when compared to SPARTA; and its computational advantage further increases as the Knudsen number decreases. At still lower Knudsen numbers, the cost of conventional DSMC limits direct comparisons.
\end{abstract}

\section{Introduction}

Hypersonic atmospheric entry of space capsules presents formidable challenges for space exploration. As a capsule re-enters Earth’s atmosphere, a strong bow shock develops upstream of the vehicle. Temperatures behind this shock drive air dissociation and partial ionization, producing a charged environment that governs radio blackout and the near-body plasma state~\cite{boyd2007,farbar2009}. Such high-enthalpy, low-density, chemically reacting flow conditions are difficult to replicate in ground-based experiments, making numerical simulation indispensable for predicting the extreme flow states. The Navier–Stokes (NS) constitutive relations for stress and heat flux cease to be valid under rarefied conditions, and a kinetic description becomes necessary.

The direct simulation Monte Carlo (DSMC) method is widely used for these flows because it models binary collisions, internal-energy exchange, and chemical reactions directly~\cite{bird1994molecular,boyd1994ionized}. It has been used to predict electron densities for the RAM-C~II flight~\cite{boyd2007}, to study charged-particle reactions for FIRE~II~\cite{farbar2009}, and to assess ambipolar transport in Stardust reentry~\cite{kaplan2022ambipolar}. DSMC is efficient at high Knudsen numbers but becomes computationally expensive in near-continuum flows because the cell size and time step must resolve the local mean free path and mean collision time, respectively. Furthermore, weakly ionized flows introduce two additional challenges associated with electrons: their mass is about five orders of magnitude smaller than that of heavy particles, so their thermal speeds and collision rates are much higher and resolving their motion can further reduce the time step significantly; and their low concentrations make sampling with neutral-species weights expensive. Electron mass scaling~\cite{boyd2007}, ambipolar diffusion~\cite{kaplan2022ambipolar}, and species-dependent weighting~\cite{boyd2007,morimoto2026} have been used to reduce these costs. Despite these treatments, DSMC simulations of three-dimensional (3D) weakly ionized hypersonic flows remain computationally expensive. 

A variety of approaches have been developed to accelerate DSMC computations for near-continuum flows.
Historically, hybrid DSMC–continuum methods were the first to tackle this challenge: they reduce the computational cost in continuum regions by solving the NS equations there while confining DSMC to rarefied zones~\cite{Schwartzentruber2007JCP,Burt2009JCP}. However, their accuracy depends on a continuum-breakdown criterion, which is non-unique and may require empirically tuned parameters~\cite{boyd1995breakdown}. Moreover, the kinetic subdomain still contains low-Knudsen-number cells and is subject to small time-step constraints. An additional complication lies in evaluating the transport coefficients required for NS closure at high temperatures, where molecular dissociation, electronic excitation, and ionization must be accounted for~\cite{istomin2017transport}.
A distinct class of particle-based methods employs simplified kinetic models to bypass the sampling of individual binary collisions within dense flow regions~\cite{gallis2000bgk,gorji2011fokkerplanck,Basov2025POF,hild2024mixtures}, where the multiscale property is achieved either by treating streaming and collision simultaneously~\cite{weixukun2026jcp,pu2026plasma} or by compensating numerical dissipation via modified collision operators~\cite{Fei2020Zhang}.
Comparatively fewer efforts have focused on improving the efficiency of pure DSMC. Pareschi and Russo introduced the time-relaxed Monte Carlo method, which increases the time step but  recovers asymptotically only the Euler limit~\cite{pareschi-2001}. Fei preserved the first-order Chapman–Enskog correction within the collision step so that the NS limit can be recovered even for time steps larger than the mean collision time~\cite{fei-2023,FEI2025114196}. To date, such approaches have not been applied to chemically reacting flows, and obtaining steady-state solutions still demands substantial transient evolution.

The direct intermittent coupling of DSMC with the general synthetic iterative scheme, termed DIG, is a recently developed method for efficient DSMC simulations~\cite{Luo2024AiA}. DIG solves the kinetic equation across the entire computational domain and intermittently supplies higher-order transport terms sampled by DSMC to macroscopic synthetic equations. These synthetic equations are advanced toward steady state and subsequently used to adjust particle distributions. Through this two-way coupling, DIG permits larger cells and longer time steps and yields substantial reductions in simulation runtime~\cite{Luo2026AMS,Luo2026_APDSMCMixtures,deng2026acta,deng2026efficient}. For instance, for hypersonic flow of chemically reacting
five-species air past an X-38-like vehicle at $Kn=0.1$,
DIG delivers a roughly 1.8× speedup over SPARTA~\cite{deng2026acta}. It consumes fewer than 1000 core-hours at \(Kn=0.1\), \(0.01\), and \(0.001\), whereas SPARTA is infeasible on our hardware for the two smaller Knudsen numbers.

Here we extend the DIG method to 11-species weakly ionized hypersonic air flows under the quasi-neutral and ambipolar approximations. We emphasize that this extension is non-trivial. Within the ambipolar approximation, an electron’s momentum and kinetic energy are determined by its individual velocity, while its mass flux across cell faces follows that of the host ion. The synthetic equations must therefore distinguish the intrinsic transport of electrons from the collective transport of ion–electron pairs, and the associated flux corrections must be sampled from these pairs. 

Section~\ref{sec:dsmc} describes the DSMC model and the sampling of heavy-particle and electron moments. Section~\ref{sec:DIG_formula} presents the synthetic equations and the DIG coupling procedure. Section~\ref{sec:cases} reports the numerical cases, and Section~\ref{sec:conclusion} concludes the paper.

\section{The traditional DSMC}\label{sec:dsmc}

\subsection{DSMC Model}

The 11‑species air mixture consists of the neutral species \(\mathrm{N_2}\), \(\mathrm{O_2}\), \(\mathrm{NO}\), \(\mathrm{N}\), and \(\mathrm{O}\), their singly charged ions \(\mathrm{N_2^+}\), \(\mathrm{O_2^+}\), \(\mathrm{NO^+}\), \(\mathrm{N^+}\), and \(\mathrm{O^+}\), together with electrons \(\mathrm{e^-}\). Elastic collisions
are modeled using the variable hard sphere (VHS) model. For \(\mathrm{N_2}\), \(\mathrm{O_2}\), and \(\mathrm{NO}\), the Larsen--Borgnakke (LB) model is used to redistribute energy between translation and the rotational and vibrational modes, where the collision numbers \(Z_{\mathrm{rot}}\) and \(Z_{\mathrm{vib}}\) govern the relaxation probabilities for the respective modes \cite{Borgnakke1975JCP}. The rotational and vibrational
collision numbers are set to $Z_{\mathrm{rot}}=5$ and
$Z_{\mathrm{vib}}=50$, respectively.

The chemical reactions are described by the total collision energy (TCE) model~\cite{bird1994molecular}.
For a collision between species $i$ and $j$, the total collision energy $E_c$ comprises the relative translational energy and the rotational and vibrational energies of both particles. The forward rate
coefficient of reaction $r$ follows the Arrhenius expression 
\begin{equation}
k_{f,r}(T) = A_r T^{b_r} \exp\!\left(-\frac{E_{a,r}}{k_B T}\right),
\label{eq:arrhenius}
\end{equation}
where $A_r$, $b_r$, and $E_{a,r}$ denote the pre-exponential factor,
temperature exponent, and activation energy, respectively. For
$E_c > E_{a,r}$, the TCE model gives the reaction probability
\begin{equation}
\begin{aligned}
P_r={}&\frac{\sqrt{\pi}\,\epsilon_r A_r}{2\sigma_{\mathrm{ref},ij}}
\sqrt{\frac{m_{ij}}{2k_BT_{\mathrm{ref},ij}}}\,
\frac{T_{\mathrm{ref},ij}^{\,1-\omega_{ij}}}{k_B^{\,b_r-1+\omega_{ij}}}\,
\frac{\Gamma\!\left(z+\tfrac52-\omega_{ij}\right)}{\Gamma\!\left(z+b_r+\tfrac32\right)}
\times\frac{(E_c - E_{a,r})^{\,b_r + z + 1/2}}{E_c^{\,z + 3/2 - \omega_{ij}}},
\end{aligned}
\label{eq:tce}
\end{equation}
where
$z$ is the effective number of internal degrees of freedom that
contribute to $E_c$, i.e., the mean of the rotational and vibrational
degrees of freedom of the two reactants. 
For the collision pair $(i,j)$, $\sigma_{\mathrm{ref},ij}$ is the
reference cross section, $T_{\mathrm{ref},ij}$ is the reference
temperature, $m_{ij}$ is the reduced mass, and $\omega_{ij}$ is the
VHS viscosity index. The symmetry factor $\epsilon_r$ equals 2
for identical reactants and 1 otherwise.
Equation~\eqref{eq:tce} follows from
inverting the Arrhenius rate over the equilibrium distribution of
$E_c$ \cite{bird1994molecular}: the probability vanishes for
$E_c\le E_{a,r}$, and it reproduces Eq.~\eqref{eq:arrhenius} when the
collision energy is sampled from its equilibrium distribution.
When multiple reaction channels are available to the same
pair, the algorithm samples the outcome from their cumulative
probabilities. If a reaction occurs, the algorithm subtracts the
reaction energy from $E_c$ and uses the LB model to partition the
remaining energy among the translational and internal modes of the
products. Reactions involving electrons use the particle
representation described in Section~\ref{sec:electron}.

The rate parameters in Eq.~\eqref{eq:arrhenius} follow the adjusted Park model of Parent et al.\ and are taken from the compilation of Morimoto et al.~\cite{morimoto2026}. Table~\ref{tab:reactions} lists the reactions and their Arrhenius parameters. The reaction energy is the energy removed after a reaction and is positive for endothermic channels.

\begin{table}[t]
\caption{Reaction rate parameters for the 11-species air model.}
\label{tab:reactions}
\centering
\footnotesize
\renewcommand{\arraystretch}{0.95}
\setlength{\tabcolsep}{4pt}
\begin{tabular}{@{}rlrrr@{}}
\hline
No. & Reaction & $A$ & $b$ & $E_{a}$ \\
 & & (m$^3$/s) & & ($10^{-19}$ J) \\
\hline
1M$_1$ & $\mathrm{N_2}+\mathrm{M_1}\to 2\mathrm{N}+\mathrm{M_1}$ & $4.982\times10^{-8}$ & $-1.60$ & 15.629 \\
1M$_2$ & $\mathrm{N_2}+\mathrm{M_2}\to 2\mathrm{N}+\mathrm{M_2}$ & $1.162\times10^{-8}$ & $-1.60$ & 15.629 \\
2M$_1$ & $\mathrm{O_2}+\mathrm{M_1}\to 2\mathrm{O}+\mathrm{M_1}$ & $1.661\times10^{-8}$ & $-1.50$ & 8.215 \\
2M$_2$ & $\mathrm{O_2}+\mathrm{M_2}\to 2\mathrm{O}+\mathrm{M_2}$ & $3.321\times10^{-9}$ & $-1.50$ & 8.215 \\
3M$_3$ & $\mathrm{NO}+\mathrm{M_3}\to \mathrm{N}+\mathrm{O}+\mathrm{M_3}$ & $1.827\times10^{-13}$ & 0 & 10.424 \\
3M$_4$ & $\mathrm{NO}+\mathrm{M_4}\to \mathrm{N}+\mathrm{O}+\mathrm{M_4}$ & $8.303\times10^{-15}$ & 0 & 10.424 \\
4a & $\mathrm{O}+\mathrm{NO}\to \mathrm{N}+\mathrm{O_2}$ & $5.048\times10^{-21}$ & 1.084 & 3.385 \\
4b & $\mathrm{N}+\mathrm{O_2}\to \mathrm{O}+\mathrm{NO}$ & $4.139\times10^{-21}$ & 1.179 & 0.553 \\
5a & $\mathrm{O}+\mathrm{N_2}\to \mathrm{N}+\mathrm{NO}$ & $9.449\times10^{-18}$ & 0.420 & 5.928 \\
5b & $\mathrm{N}+\mathrm{NO}\to \mathrm{O}+\mathrm{N_2}$ & $4.394\times10^{-19}$ & 0.513 & 0 \\
6a & $\mathrm{N}+\mathrm{O}\to \mathrm{NO^+}+\mathrm{e^-}$ & $8.801\times10^{-18}$ & 0 & 4.418 \\
6b & $\mathrm{NO^+}+\mathrm{e^-}\to \mathrm{N}+\mathrm{O}$ & $9.748\times10^{-13}$ & $-0.300$ & 0.014 \\
7a & $\mathrm{O}+\mathrm{O}\to \mathrm{O_2^+}+\mathrm{e^-}$ & $1.827\times10^{-17}$ & 0 & 11.211 \\
7b & $\mathrm{O_2^+}+\mathrm{e^-}\to \mathrm{O}+\mathrm{O}$ & $2.524\times10^{-12}$ & $-0.341$ & 0.122 \\
8a & $\mathrm{N}+\mathrm{N}\to \mathrm{N_2^+}+\mathrm{e^-}$ & $3.321\times10^{-17}$ & 0 & 9.347 \\
8b & $\mathrm{N_2^+}+\mathrm{e^-}\to \mathrm{N}+\mathrm{N}$ & $7.722\times10^{-13}$ & $-0.249$ & 0.001 \\
9a & $\mathrm{NO^+}+\mathrm{O}\to \mathrm{N^+}+\mathrm{O_2}$ & $1.661\times10^{-18}$ & 0.500 & 10.659 \\
9b & $\mathrm{N^+}+\mathrm{O_2}\to \mathrm{NO^+}+\mathrm{O}$ & $3.040\times10^{-18}$ & 0.290 & 0 \\
10a & $\mathrm{N^+}+\mathrm{N_2}\to \mathrm{N_2^+}+\mathrm{N}$ & $1.661\times10^{-18}$ & 0.500 & 1.684 \\
10b & $\mathrm{N}+\mathrm{N_2^+}\to \mathrm{N_2}+\mathrm{N^+}$ & $2.343\times10^{-14}$ & $-0.610$ & 0 \\
11a & $\mathrm{O_2^+}+\mathrm{N}\to \mathrm{N^+}+\mathrm{O_2}$ & $1.445\times10^{-16}$ & 0.140 & 3.949 \\
11b & $\mathrm{N^+}+\mathrm{O_2}\to \mathrm{O_2^+}+\mathrm{N}$ & $2.189\times10^{-21}$ & 1.227 & 0 \\
12a & $\mathrm{O^+}+\mathrm{NO}\to \mathrm{N^+}+\mathrm{O_2}$ & $2.325\times10^{-25}$ & 1.900 & 3.673 \\
12b & $\mathrm{N^+}+\mathrm{O_2}\to \mathrm{O^+}+\mathrm{NO}$ & $2.443\times10^{-26}$ & 2.102 & 0 \\
13a & $\mathrm{O_2^+}+\mathrm{N_2}\to \mathrm{N_2^+}+\mathrm{O_2}$ & $1.644\times10^{-17}$ & 0 & 5.619 \\
13b & $\mathrm{N_2^+}+\mathrm{O_2}\to \mathrm{O_2^+}+\mathrm{N_2}$ & $4.589\times10^{-18}$ & $-0.037$ & 0 \\
14a & $\mathrm{O_2^+}+\mathrm{O}\to \mathrm{O^+}+\mathrm{O_2}$ & $6.642\times10^{-18}$ & $-0.090$ & 2.485 \\
14b & $\mathrm{O^+}+\mathrm{O_2}\to \mathrm{O_2^+}+\mathrm{O}$ & $4.993\times10^{-18}$ & $-0.004$ & 0 \\
15a & $\mathrm{NO^+}+\mathrm{N}\to \mathrm{O^+}+\mathrm{N_2}$ & $5.646\times10^{-17}$ & $-1.080$ & 1.767 \\
15b & $\mathrm{O^+}+\mathrm{N_2}\to \mathrm{NO^+}+\mathrm{N}$ & $3.970\times10^{-18}$ & $-0.710$ & 0 \\
16a & $\mathrm{NO^+}+\mathrm{O_2}\to \mathrm{O_2^+}+\mathrm{NO}$ & $3.985\times10^{-17}$ & 0.410 & 4.501 \\
16b & $\mathrm{O_2^+}+\mathrm{NO}\to \mathrm{NO^+}+\mathrm{O_2}$ & $6.195\times10^{-16}$ & $-0.050$ & 0 \\
17a & $\mathrm{NO^+}+\mathrm{O}\to \mathrm{O_2^+}+\mathrm{N}$ & $1.195\times10^{-17}$ & 0.290 & 6.710 \\
17b & $\mathrm{O_2^+}+\mathrm{N}\to \mathrm{NO^+}+\mathrm{O}$ & $8.918\times10^{-13}$ & $-0.969$ & 0 \\
18a & $\mathrm{O^+}+\mathrm{N_2}\to \mathrm{N_2^+}+\mathrm{O}$ & $1.511\times10^{-18}$ & 0.360 & 3.148 \\
18b & $\mathrm{N_2^+}+\mathrm{O}\to \mathrm{O^+}+\mathrm{N_2}$ & $1.978\times10^{-18}$ & 0.109 & 0 \\
19a & $\mathrm{NO^+}+\mathrm{N}\to \mathrm{N_2^+}+\mathrm{O}$ & $1.196\times10^{-16}$ & 0 & 4.901 \\
19b & $\mathrm{N_2^+}+\mathrm{O}\to \mathrm{NO^+}+\mathrm{N}$ & $1.744\times10^{-18}$ & 0.302 & 0 \\
\hline
\end{tabular}

\smallskip
\parbox{\textwidth}{\footnotesize $\mathrm{M_1}=\{\mathrm{N},\mathrm{O}\}$, $\mathrm{M_2}=\{\mathrm{N_2},\mathrm{O_2},\mathrm{NO}\}$, $\mathrm{M_3}=\{\mathrm{N},\mathrm{O},\mathrm{NO}\}$, $\mathrm{M_4}=\{\mathrm{N_2},\mathrm{O_2}\}$.}
\end{table}

\subsection{Ambipolar Diffusion}\label{sec:electron}

Ionization reactions produce electrons and positive ions. 
The electron mass is about five orders of magnitude smaller than that of heavy particles such as $\mathrm{N_2}$ molecules. At the same translational temperature, electrons therefore have much higher thermal speeds, and tracking their motion across cells requires a much smaller time step, which makes the simulation prohibitive.

Kaplan and Oran~\cite{kaplan2022ambipolar}, in their DSMC simulations of Stardust reentry, found that the Debye length in the bow shock and wake is orders of magnitude smaller than the mean free path. This scale separation supports the use of the ambipolar diffusion approximation in these regions. Under the ambipolar diffusion approximation, each singly charged
ion carries one electron, which moves with its host ion across
cell faces. Meanwhile, the electron retains its own
3D microscopic velocity for evaluating the
relative collision velocity, collision energy, momentum, and
kinetic energy. Consequently, the velocity that determines
the electron momentum and kinetic energy differs from that
governing its transport in physical space. This distinction
requires a reformulation of the macroscopic synthetic equations
in DIG to ensure consistency with the microscopic particle
transport. 
Furthermore, local charge neutrality must be
preserved when the particle distribution is adjusted using
the macroscopic solution. For the 11-species air mixture
considered here, the electron number density satisfies
\begin{equation}
\label{eq:quasi-neutral}
n_e = n_{\mathrm{N_2^+}} + n_{\mathrm{O_2^+}} + n_{\mathrm{NO^+}}
      + n_{\mathrm{N^+}} + n_{\mathrm{O^+}}.
\end{equation}

\subsection{Sampling of Heavy-Particle and Electron Moments}\label{sec:sampling}

To satisfy the local charge neutrality condition in Eq.~\eqref{eq:quasi-neutral} during sampling, we assign each electron the same statistical weight as its host ion. At each sampling step, a simulated neutral particle contributes one sample, and a simulated ion contributes one ion sample and one electron sample at the same position. For all eleven species, we evaluate the velocity moments using each particle's own microscopic velocity. To evaluate the electron fluxes across cell faces, we also sample the joint moments of the electron and host-ion velocities.

\textbf{Species moments.}
Let $\mathcal H$ denote the ten heavy species and $\mathcal I\subset\mathcal H$ the five singly charged ion species. Each simulated particle of species $s\in\mathcal H\cup\{e\}$ represents $N_{\mathrm{eff},s}=W_c\omega_s$ real particles, where $W_c$ is the cell weight. To increase the number of charged particle samples in weakly ionized flows, we set the relative weight $\omega_s=1$ for neutrals and $\omega_s=W_r<1$ for ions and electrons.

Following Refs.~\cite{deng2026efficient,huang2026parallel}, we accumulate $N_{p,s}$ samples of species $s$ over $K$ sampling steps in a cell of volume $V_c$ (unit depth in two dimensions). Let $m_s$ be the particle mass and $\boldsymbol v_{s,p}$ the microscopic velocity of sample $p$. The number density, mass density, and mean velocity are given by
\begin{equation}
 n_s=\frac{N_{\mathrm{eff},s}N_{p,s}}{K V_c},\qquad
 \rho_s=m_s n_s,\qquad
 \boldsymbol u_s=\frac{1}{N_{p,s}}\sum_{p=1}^{N_{p,s}}\boldsymbol v_{s,p}.
 \label{eq:species-density}
\end{equation}
For $N_{p,s}=0$, we set the density and fluxes to zero and omit the mean quantities. Otherwise, let $\langle\cdot\rangle_s$ denote the average over the $N_{p,s}$ samples and $\boldsymbol c_{s,p}=\boldsymbol v_{s,p}-\boldsymbol u_s$ the peculiar velocity. The pressure tensor, translational temperature, and translational heat flux are
\begin{equation}
 \boldsymbol P_s=\rho_s\langle\boldsymbol c_{s,p}\otimes\boldsymbol c_{s,p}\rangle_s,\qquad
 T_{\mathrm{tra},s}=\frac{m_s}{3k_B}\langle|\boldsymbol c_{s,p}|^2\rangle_s,\qquad
 \boldsymbol q_{\mathrm{tra},s}=\frac{\rho_s}{2}
 \langle|\boldsymbol c_{s,p}|^2\boldsymbol c_{s,p}\rangle_s .
 \label{eq:heavy-moments}
\end{equation}
Here $\boldsymbol P_s=p_{t,s}\boldsymbol I+\boldsymbol\sigma_s$, where $p_{t,s}=n_s k_B T_{\mathrm{tra},s}$ is the translational pressure, $\boldsymbol I$ the identity tensor, and $\boldsymbol\sigma_s$ the deviatoric stress tensor. For electrons, Eq.~\eqref{eq:heavy-moments} gives $\boldsymbol P_e$, $T_e=T_{\mathrm{tra},e}$, and $\boldsymbol q_{\mathrm{tra},e}$ with $\boldsymbol c_{e,p}=\boldsymbol v_{e,p}-\boldsymbol u_e$.

For a rotational or vibrational mode $m$, let $I_{m,s,p}$ denote the energy of particle $p$ in this mode and $d_{m,s}$ the corresponding number of degrees of freedom. The modal energy density and heat flux are
\begin{equation}
 \rho_s E_{m,s}=n_s\langle I_{m,s,p}\rangle_s
 =\frac{d_{m,s}}{2}n_s k_B T_{m,s},\qquad
 \boldsymbol q_{m,s}=n_s\langle I_{m,s,p}\boldsymbol c_{s,p}\rangle_s,\qquad
 m\in\{\mathrm{rot},\mathrm{vib}\}.
 \label{eq:heavy-energy}
\end{equation}
An absent mode contributes zero energy and heat flux. Summing over all modes gives the internal energy density and heat flux of species $s$,
\begin{equation}
 U_s=\tfrac32 n_s k_B T_{\mathrm{tra},s}+\rho_s E_{\mathrm{rot},s}+\rho_s E_{\mathrm{vib},s},\qquad
 \boldsymbol q_s=\boldsymbol q_{\mathrm{tra},s}+\boldsymbol q_{\mathrm{rot},s}+\boldsymbol q_{\mathrm{vib},s}.
 \label{eq:species-internal-heat}
\end{equation}
For electrons, only translation contributes, so $U_e=\tfrac32 n_e k_B T_e$ and $\boldsymbol q_e=\boldsymbol q_{\mathrm{tra},e}$. In Sec.~\ref{sec:DIG_formula}.A, the sums for the mixture pressure tensor and heat flux include $\boldsymbol P_e$ and $\boldsymbol q_e$, respectively.

\textbf{Electron fluxes under ambipolar diffusion.}
The electron mass, momentum, and kinetic energy per unit volume can now be written as
\begin{equation}
 \frac{\rho_e}{N_{p,e}}\sum_{p=1}^{N_{p,e}}
 \left(1,\ \boldsymbol v_{e,p},\ \tfrac12|\boldsymbol v_{e,p}|^2\right)
 =\left(\rho_e,\ \rho_e\boldsymbol u_e,\ U_e+\tfrac12\rho_e|\boldsymbol u_e|^2\right).
 \label{eq:electron-temperature}
\end{equation}
A heavy particle carries its momentum and energy across a cell face at its own microscopic velocity. Under the ambipolar diffusion approximation of Sec.~\ref{sec:electron}, electron $p$ crosses the face at the velocity $\boldsymbol v_{i,p}$ of its host ion. Hence, for a face with unit normal $\boldsymbol n$, we multiply each summand in Eq.~\eqref{eq:electron-temperature} by $\boldsymbol v_{i,p}\cdot\boldsymbol n$ to obtain the electron mass, momentum, and kinetic energy fluxes, respectively,
\begin{equation}
 \frac{\rho_e}{N_{p,e}}\sum_{p=1}^{N_{p,e}}(\boldsymbol v_{i,p}\cdot\boldsymbol n),\qquad
 \frac{\rho_e}{N_{p,e}}\sum_{p=1}^{N_{p,e}}\boldsymbol v_{e,p}(\boldsymbol v_{i,p}\cdot\boldsymbol n),\qquad
 \frac{\rho_e}{2N_{p,e}}\sum_{p=1}^{N_{p,e}}|\boldsymbol v_{e,p}|^2(\boldsymbol v_{i,p}\cdot\boldsymbol n).
 \label{eq:electron-host-flux}
\end{equation}
Defining the ambipolar streaming velocity as $\boldsymbol u_a=N_{p,e}^{-1}\sum_{p=1}^{N_{p,e}}\boldsymbol v_{i,p}$, we obtain the electron mass flux $\rho_e\boldsymbol u_a\cdot\boldsymbol n$. For the momentum and energy fluxes, we form the products in Eq.~\eqref{eq:electron-host-flux} for each electron--ion pair before averaging to retain the correlation with the host-ion velocity. In Sec.~\ref{sec:DIG_formula}.A, we evaluate the reference fluxes using the electron velocity $\boldsymbol v_{e,p}$ for streaming. Subtracting these reference fluxes from the three fluxes in Eq.~\eqref{eq:electron-host-flux} gives the mass, momentum, and energy flux corrections $-\boldsymbol D\cdot\boldsymbol n$, $\boldsymbol C_M\cdot\boldsymbol n$, and $\boldsymbol C_E\cdot\boldsymbol n$, respectively.

\section{Boost DSMC simulation by macroscopic synthetic equations}\label{sec:DIG_formula}

As shown in Sec.~\ref{sec:sampling}, ambipolar diffusion introduces additional contributions to the mass, momentum, and energy fluxes. We extend the macroscopic synthetic equations developed for chemically reacting flows~\cite{deng2026efficient,deng2026acta} to account for these contributions.

\subsection{Macroscopic Synthetic Equations}

We retain the single-velocity, single-temperature formulation of Refs.~\cite{deng2026efficient,deng2026acta}. The mixture density and momentum density are
\begin{equation}
 \rho=\sum_s\rho_s,\qquad
 \rho\boldsymbol u=\sum_s\rho_s\boldsymbol u_s .
 \label{eq:mixture-density}
\end{equation}
The sum over $s$ includes all eleven species. For each species, the mass fraction is $Y_s=\rho_s/\rho$ and the diffusion velocity is $\boldsymbol w_s=\boldsymbol u_s-\boldsymbol u$. For each electron--ion pair in Eq.~\eqref{eq:electron-host-flux}, we define the velocity difference $\delta\boldsymbol v_p=\boldsymbol v_{i,p}-\boldsymbol v_{e,p}$. The brackets $\langle\cdot\rangle_e$ denote an average over the $N_{p,e}$ pairs.

\textbf{Mass conservation.}
Let $\widehat{\boldsymbol J}_s=\rho_s\boldsymbol w_s$. For heavy species, this is the diffusion flux. For electrons, Eq.~\eqref{eq:electron-host-flux} gives the diffusion flux relative to the mixture as $\rho_e(\boldsymbol u_a-\boldsymbol u)=\widehat{\boldsymbol J}_e-\boldsymbol D$, where
\[
 \boldsymbol D=\rho_e(\boldsymbol u_e-\boldsymbol u_a)
 =-\rho_e\langle\delta\boldsymbol v_p\rangle_e .
\]
The species mass balance is
\begin{equation}
 \partial_t(\rho Y_s)+\nabla\cdot\left(\rho Y_s\boldsymbol u+\widehat{\boldsymbol J}_s-\delta_{se}\boldsymbol D\right)
 =\dot\omega_s ,
 \label{eq:syn-species}
\end{equation}
where $\dot\omega_s$ is the mass production rate of species $s$, and $\delta_{se}$ is unity for electrons and zero otherwise. Since $\sum_s\widehat{\boldsymbol J}_s=0$ by Eq.~\eqref{eq:mixture-density} and $\sum_s\dot\omega_s=0$, summing Eq.~\eqref{eq:syn-species} over all species gives
\begin{equation}
 \partial_t\rho+\nabla\cdot(\rho\boldsymbol u-\boldsymbol D)=0 .
 \label{eq:syn-mass}
\end{equation}

\textbf{Momentum conservation.}
Transforming the species pressure tensors in Sec.~\ref{sec:sampling} to the mixture frame gives
\begin{equation}
 \boldsymbol P=\sum_s\left(\boldsymbol P_s+
 \rho_s\boldsymbol w_s\otimes\boldsymbol w_s\right).
 \label{eq:mixture-pressure}
\end{equation}
As shown in our previous work~\cite{deng2026efficient,deng2026acta}, the mixture pressure tensor includes the effective thermodynamic pressure, bulk viscous stress, species deviatoric stresses, and the additional stress induced by species diffusion. Each electron carries momentum $m_e\boldsymbol v_{e,p}$ across a cell face at the velocity of its host ion. Equation~\eqref{eq:electron-host-flux} thus gives the momentum flux correction
\[
 \boldsymbol C_M=\rho_e\langle\boldsymbol v_{e,p}\otimes\delta\boldsymbol v_p\rangle_e .
\]
The tensor divergence acts on the second index, so the correction across a face with unit normal $\boldsymbol n$ is $\boldsymbol C_M\cdot\boldsymbol n$.

The momentum balance is
\begin{equation}
 \partial_t(\rho\boldsymbol u)+\nabla\cdot\left(\rho\boldsymbol u\otimes\boldsymbol u+\boldsymbol P+\boldsymbol C_M\right)=0 .
 \label{eq:syn-momentum}
\end{equation}

\textbf{Energy conservation.}
The total sensible energy density of the mixture excludes formation energy and is given by
\begin{equation}
 \rho E=\sum_s\left(U_s+\tfrac12\rho_s|\boldsymbol u_s|^2\right),
 \label{eq:mixture-energy}
\end{equation}
where $U_s$ is the internal energy density of species $s$ defined in Eq.~\eqref{eq:species-internal-heat}.
Transforming the species heat fluxes in Sec.~\ref{sec:sampling} to the mixture frame gives
\begin{equation}
 \boldsymbol q=\sum_s\left\{\boldsymbol q_s+
 (U_s+\tfrac12\rho_s|\boldsymbol w_s|^2)\boldsymbol w_s+
 \boldsymbol P_s\cdot\boldsymbol w_s\right\},
 \label{eq:mixture-heat-flux}
\end{equation}
where $\boldsymbol q_s$ is the heat flux of species $s$ defined in Eq.~\eqref{eq:species-internal-heat}.
This expression accounts for the species heat fluxes, diffusive enthalpy and kinetic energy fluxes, and the work of species deviatoric stresses associated with diffusion~\cite{deng2026efficient,deng2026acta}. Each electron carries kinetic energy $\tfrac12 m_e|\boldsymbol v_{e,p}|^2$, so Eq.~\eqref{eq:electron-host-flux} gives the energy flux correction
\[
 \boldsymbol C_E=\tfrac12\rho_e\langle|\boldsymbol v_{e,p}|^2\,\delta\boldsymbol v_p\rangle_e .
\]
The sensible energy balance is
\begin{equation}
 \partial_t(\rho E)+\nabla\cdot\left(\rho E\boldsymbol u+\boldsymbol u\cdot\boldsymbol P+\boldsymbol q+\boldsymbol C_E\right)=S_E ,
 \label{eq:syn-energy}
\end{equation}
where $S_E$ accounts for chemical heat release or absorption. For the local mass fractions $Y_s$, the specific sensible internal energy $e$ determines the effective mixture temperature $T_{\mathrm{eff}}$ through
\begin{equation}
 \rho e(T_{\mathrm{eff}})=\rho E-\tfrac12\rho|\boldsymbol u|^2 .
 \label{eq:syn-temperature}
\end{equation}

\subsection{Higher-order constitutive relations}

In rarefied gas flows, the Navier–Stokes constitutive relations may become inaccurate owing to strong nonequilibrium effects. To account for these effects, DIG supplements the Navier–Stokes constitutive relations with higher-order terms extracted from DSMC simulations~\cite{Luo2024AiA,deng2026efficient}.

Let $\boldsymbol U=(\rho,\{\rho Y_s\}_s,\rho\boldsymbol u,\rho E)$ denote the conserved state. With $T_{\mathrm{eff}}$ determined by Eq.~\eqref{eq:syn-temperature}, we separate the thermodynamic pressure $p_{\mathrm{eff}}=k_B T_{\mathrm{eff}}\sum_s n_s$ from the pressure tensor. We collect the transport and chemical source terms that require closure in Eqs.~\eqref{eq:syn-species}--\eqref{eq:syn-energy} into
\[
 \mathcal F=\left(\{\widehat{\boldsymbol J}_s\}_s,\,
 \boldsymbol P-p_{\mathrm{eff}}\boldsymbol I,\,
 \boldsymbol q,\,-\boldsymbol D,\,\boldsymbol C_M,\,\boldsymbol C_E,\,
 \{\dot\omega_s\}_s,\,S_E\right).
\]
Following our previous work~\cite{deng2026efficient,deng2026acta}, we use the Navier--Stokes constitutive relations as the low-order (LO) approximation to the transport terms. In this approximation, $\boldsymbol P-p_{\mathrm{eff}}\boldsymbol I$ is the sum of the deviatoric stress $\boldsymbol\sigma^{\mathrm{LO}}$ and the bulk viscous stress $\boldsymbol\Pi_b^{\mathrm{LO}}$. The heat flux includes both heat conduction and enthalpy transport by species diffusion. Thus,
\[
\begin{aligned}
 \widehat{\boldsymbol J}_s^{\mathrm{LO}}
 &=-\rho D_s\nabla Y_s,\\
 \boldsymbol\sigma^{\mathrm{LO}}
 &=-\mu\left[\nabla\boldsymbol u+(\nabla\boldsymbol u)^{\mathsf T}
 -\tfrac23(\nabla\cdot\boldsymbol u)\boldsymbol I\right],\\
 \boldsymbol\Pi_b^{\mathrm{LO}}
 &=-\mu_b(\nabla\cdot\boldsymbol u)\boldsymbol I,\\
 \boldsymbol q^{\mathrm{LO}}
 &=-\kappa\nabla T_{\mathrm{eff}}
 +\sum_s h_s(T_{\mathrm{eff}})\widehat{\boldsymbol J}_s^{\mathrm{LO}} .
\end{aligned}
\]
Here $D_s$ and $h_s$ are the diffusion coefficient and specific sensible enthalpy of species $s$, respectively, and $\mu$, $\mu_b$, and $\kappa$ are the shear viscosity, bulk viscosity, and thermal conductivity of the mixture. We apply Fick's law to the independent species and determine the remaining diffusion fluxes from mass and charge conservation.

For each reaction channel $r$ in Table~\ref{tab:reactions}, the rate coefficient in Eq.~\eqref{eq:arrhenius} is evaluated at $T_{\mathrm{eff}}$. The low-order species mass production rates and sensible energy source are
\[
 \dot\omega_s^{\mathrm{LO}}=m_s\sum_r\nu_{s,r}\mathcal R_r,\qquad
 S_E^{\mathrm{LO}}=\sum_r Q_r\mathcal R_r,\qquad
 \mathcal R_r=k_{f,r}(T_{\mathrm{eff}})\prod_j n_j^{\nu'_{j,r}} .
\]
The net stoichiometric coefficient is $\nu_{s,r}=\nu''_{s,r}-\nu'_{s,r}$, where $\nu'_{s,r}$ and $\nu''_{s,r}$ are the reactant and product stoichiometric coefficients, respectively. The sensible energy change $Q_r$ per reaction is the negative of the energy removed from the colliding particles in Sec.~\ref{sec:dsmc}.A. Thus, $Q_r<0$ for an endothermic reaction.

The single-velocity closure provides no independent model for the three ambipolar corrections in Sec.~\ref{sec:DIG_formula}.A. We therefore set
\[
 \boldsymbol D^{\mathrm{LO}}=\boldsymbol 0,\qquad
 \boldsymbol C_M^{\mathrm{LO}}=\boldsymbol 0,\qquad
 \boldsymbol C_E^{\mathrm{LO}}=\boldsymbol 0 .
\]

At the $k$th coupling exchange, the particle moments and reaction events recorded over the same sampling window provide the state $\boldsymbol U_k^*$ and the fluxes and sources $\mathcal F_k^{\mathrm{DSMC}}$. Evaluating the above low-order expressions at $\boldsymbol U_k^*$ with the corresponding spatial gradients gives $\mathcal F^{\mathrm{LO}}(\boldsymbol U_k^*)$. The higher-order correction is then
\begin{equation}
 \Delta\mathcal F_k=\mathcal F_k^{\mathrm{DSMC}}-\mathcal F^{\mathrm{LO}}(\boldsymbol U_k^*).
 \label{eq:ho-difference}
\end{equation}
Thus, the three ambipolar corrections enter $\Delta\mathcal F_k$ in full through the paired samples in Eq.~\eqref{eq:electron-host-flux}. The diffusion stress in Eq.~\eqref{eq:mixture-pressure} and the diffusive kinetic energy flux and stress work in Eq.~\eqref{eq:mixture-heat-flux} also have no low-order counterparts. They enter $\Delta\mathcal F_k$ through the sampled $\boldsymbol P$ and $\boldsymbol q$, respectively.

Between coupling exchanges, we hold $\Delta\mathcal F_k$ fixed. At each macroscopic iteration $\ell$, we reevaluate the low-order fluxes and chemical source terms at the current state $\boldsymbol U_k^{(\ell)}$ and obtain
\begin{equation}
 \mathcal F_k^{(\ell)}=\mathcal F^{\mathrm{LO}}(\boldsymbol U_k^{(\ell)})+\Delta\mathcal F_k .
 \label{eq:ho-flux}
\end{equation}
When $\boldsymbol U_k^{(\ell)}=\boldsymbol U_k^*$, Eq.~\eqref{eq:ho-flux} recovers both the fluxes and the chemical source terms sampled by DSMC.

\subsection{Flowchart of DIG }\label{sec:feedback}

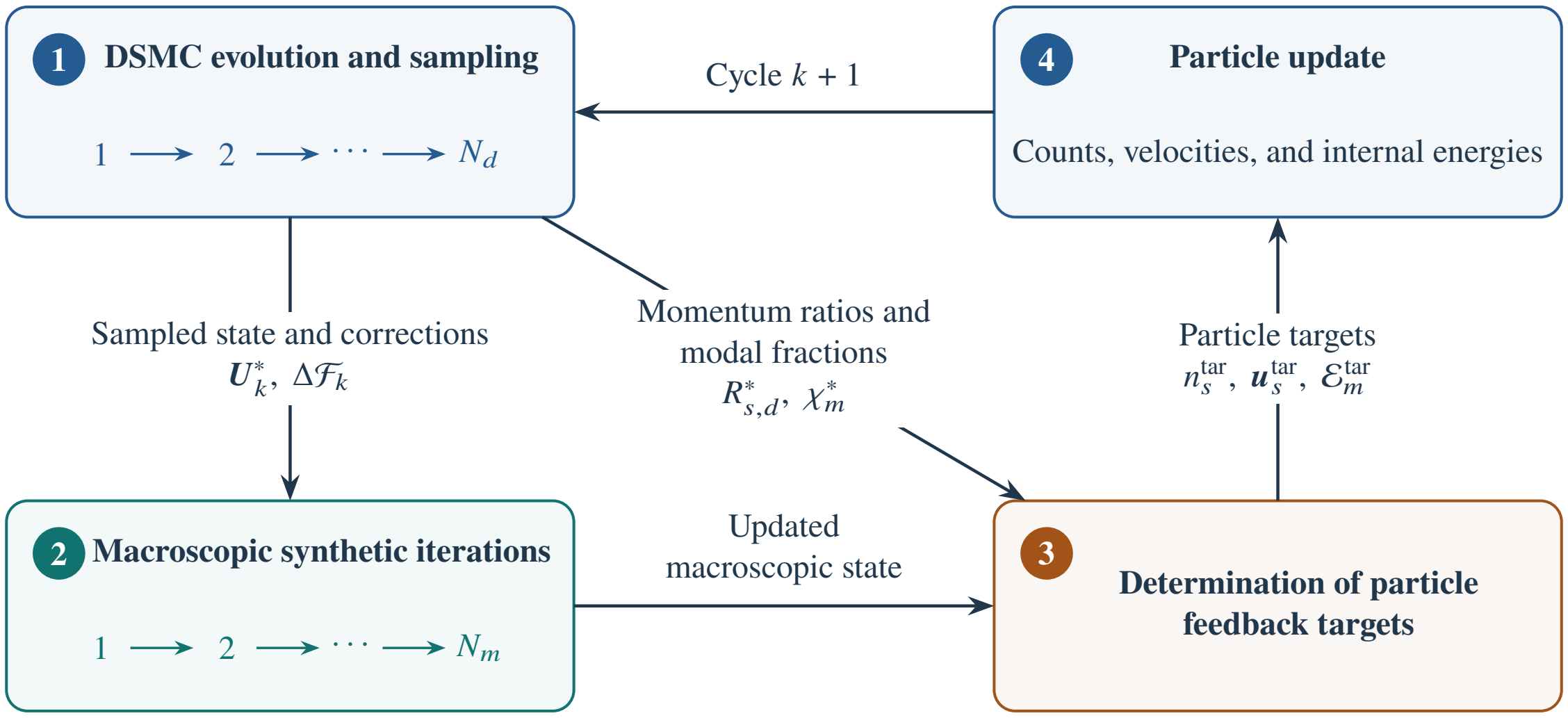
\begin{figure}[!t]
\centering
\begin{tikzpicture}[x=1mm,y=1mm,font=\small,
  stage/.style={rounded corners=2mm,draw=#1,fill=#1!5,line width=.75pt},
  badge/.style={circle,fill=#1,text=white,font=\small\bfseries,inner sep=0pt,minimum size=5mm},
  flow/.style={-{Stealth[length=2.5mm,width=1.8mm]},line width=.85pt,draw=ink},
  note/.style={fill=white,inner sep=2.5pt,align=center,text=ink},
  title/.style={font=\small\bfseries,align=center,text=ink}]
\definecolor{ink}{HTML}{20364B}
\definecolor{micro}{HTML}{245B91}
\definecolor{macroflow}{HTML}{10736F}
\definecolor{feedback}{HTML}{A25418}
\draw[stage=micro] (0,47) rectangle (54,67);
\draw[stage=macroflow] (0,0) rectangle (54,20);
\draw[stage=feedback] (94,0) rectangle (148,20);
\draw[stage=micro] (94,47) rectangle (148,67);
\foreach \x/\y/\i/\col in {5/62/1/micro,5/15/2/macroflow,99/15/3/feedback,99/62/4/micro}
  \node[badge=\col] at (\x,\y) {\i};
\node[title] at (30,62) {DSMC evolution and sampling};
\node[title] at (30,15) {Macroscopic synthetic iterations};
\foreach \y/\last/\col in {53/d/micro,6/m/macroflow}{
  \foreach \x in {9,21,33}
    \draw[draw=\col,line width=.65pt,-{Stealth[length=1.8mm]}] (\x+2.8,\y) -- (\x+8.8,\y);
  \foreach \x/\val in {9/1,21/2,33/\cdots,45/N_{\last}}
    \node[fill=\col!5,text=\col,inner sep=1.5pt] at (\x,\y) {$\val$};
}
\node[title] at (123,10) {Determination of particle\\feedback targets};
\node[title] at (121,62) {Particle update};
\node[text=ink] at (121,53) {Counts, velocities, and internal energies};
\draw[flow] (27,47) -- node[note]{Sampled state and corrections\\$\boldsymbol U_k^*,\ \Delta\mathcal F_k$} (27,20);
\draw[flow] (54,10) -- node[note,above=1mm]{Updated\\macroscopic state} (94,10);
\draw[flow] (121,20) -- node[note]{Particle targets\\$n_s^{\mathrm{tar}},\ \boldsymbol u_s^{\mathrm{tar}},\ \mathcal E_m^{\mathrm{tar}}$} (121,47);
\draw[flow] (51,47) -- node[note]{Momentum ratios and\\modal fractions\\$R_{s,d}^*,\ \chi_m^*$} (97,20);
\draw[flow] (94,57) -- node[note,above=.8mm]{Cycle $k+1$} (54,57);
\end{tikzpicture}

\caption{A unit DIG coupling cycle for weakly ionized air flows. %
}
\label{fig:dig-coupling-cycle}
\end{figure}

Figure~\ref{fig:dig-coupling-cycle} illustrates the $k$-th DIG coupling cycle for weakly ionized air under the ambipolar diffusion approximation, from DSMC sampling through the solution of the macroscopic synthetic equations to the adjustment of the particle distribution.

\textbf{Step 1: DSMC evolution and sampling.}
The Air-11 solver advances $N_d$ DSMC steps with attached electrons, ionization reactions, and rare-species weighting. 
The synthetic solver receives the sampled state $\boldsymbol U_k^*$ and the corrections $\Delta\mathcal F_k$ to the transport fluxes and chemical source terms from Eq.~\eqref{eq:ho-difference}.
Each cell also retains the species momentum ratios and modal energy fractions from the same window for particle feedback.

\textbf{Step 2: Macroscopic synthetic iterations.}
Starting from $\boldsymbol U_k^*$, the synthetic solver performs up to $N_m$ iterations of Eqs.~\eqref{eq:syn-species}--\eqref{eq:syn-energy} while keeping the particles fixed. At each iteration, the solver updates the low-order transport fluxes and chemical source terms in Eq.~\eqref{eq:ho-flux} while retaining the same correction $\Delta\mathcal F_k$.

\textbf{Step 3: Determination of particle feedback targets.}
A single mixture velocity and temperature cannot determine all species velocities and modal energies. The two arrows entering the lower-right box in Fig.~\ref{fig:dig-coupling-cycle} show the inputs needed for this reconstruction, namely the updated macroscopic state and the stored DSMC statistics. The target densities satisfy $n_h^{\mathrm{tar}}=\rho_h^{\mathrm{tar}}/m_h$ and $n_e^{\mathrm{tar}}=\sum_{i\in\mathcal I}n_i^{\mathrm{tar}}$.

Following the five-species DIG formulation~\cite{deng2026acta}, we write the velocity reconstruction in terms of the fraction of mixture momentum carried by each species. Let $M_d=\rho u_d$ denote the mixture momentum density in direction $d$. For $s\in\mathcal H\cup\{e\}$, the reconstruction preserves the DSMC momentum ratio $R_{s,d}^*$ when assigning the updated mixture momentum to species $s$,
\begin{equation}
 R_{s,d}^*=\frac{\rho_s^*u_{s,d}^*}{M_d^*},\qquad
 u_{s,d}^{\mathrm{tar}}=\frac{R_{s,d}^*M_d^{\mathrm{tar}}}{\rho_s^{\mathrm{tar}}}.
 \label{eq:feedback-momentum-ratio}
\end{equation}
Here $*$ denotes the DSMC sampling window and $\mathrm{tar}$ denotes the target state. The ratio applies to nonzero sampled momentum components and species with positive target density. The reconstructed velocities specify the centers of the particle velocity distributions. Electron streaming remains tied to the host ions as described in Section~\ref{sec:electron}.

The kinetic energy of the reconstructed species mean velocities is subtracted from the target total sensible energy. The sampled modal fractions partition the remaining thermal energy,
\begin{equation}
 \chi_m^*=\frac{\mathcal E_m^*}
 {\mathcal E_{\mathrm{tra}}^*+\mathcal E_{\mathrm{rot}}^*+\mathcal E_{\mathrm{vib}}^*},
 \qquad \mathcal E_m^{\mathrm{tar}}=\chi_m^*\mathcal E_{\mathrm{th}}^{\mathrm{tar}},
 \qquad m\in\{\mathrm{tra},\mathrm{rot},\mathrm{vib}\}.
 \label{eq:feedback-modal-target}
\end{equation}

\textbf{Step 4: Particle update.}
Stochastic rounding of $n_h^{\mathrm{tar}}V_c/N_{\mathrm{eff},h}$ sets the particle count for each heavy species. Adding or removing each ion together with its equally weighted electron preserves local quasi-neutrality.

We then recompute the species means $\boldsymbol u_s^{\mathrm{pre}}$ and weighted cell energies $\mathcal E_m^{\mathrm{pre}}$ before rescaling. The translational energy includes fluctuations about each species mean, including those of electrons. The scaling factors are
\begin{equation}
 k_{\mathrm{tra}}=\sqrt{\frac{\mathcal E_{\mathrm{tra}}^{\mathrm{tar}}}
                              {\mathcal E_{\mathrm{tra}}^{\mathrm{pre}}}},\qquad
 k_{\mathrm{rot}}=\frac{\mathcal E_{\mathrm{rot}}^{\mathrm{tar}}}
                       {\mathcal E_{\mathrm{rot}}^{\mathrm{pre}}},\qquad
 k_{\mathrm{vib}}=\frac{\mathcal E_{\mathrm{vib}}^{\mathrm{tar}}}
                       {\mathcal E_{\mathrm{vib}}^{\mathrm{pre}}}.
 \label{eq:feedback-scaling}
\end{equation}
All species share $k_{\mathrm{tra}}$. Modes with zero energy are left unchanged. For each particle and its available modes,
\begin{equation}
 \begin{aligned}
 \boldsymbol v_{s,p}^{\mathrm{new}}
 &=\boldsymbol u_s^{\mathrm{tar}}
 +k_{\mathrm{tra}}(\boldsymbol v_{s,p}^{\mathrm{pre}}-\boldsymbol u_s^{\mathrm{pre}}),\quad
 I_{\mathrm{rot},s,p}^{\mathrm{new}}=k_{\mathrm{rot}}I_{\mathrm{rot},s,p}^{\mathrm{pre}},\quad
 I_{\mathrm{vib},s,p}^{\mathrm{new}}=k_{\mathrm{vib}}I_{\mathrm{vib},s,p}^{\mathrm{pre}} .
 \end{aligned}
 \label{eq:feedback-particle-update}
\end{equation}
The updated particles in the upper-right box of Fig.~\ref{fig:dig-coupling-cycle} start cycle $k+1$.

\section{Numerical Cases}\label{sec:cases}

We assess DIG for three weakly ionized hypersonic air flows by comparing its predictions with those of the open-source DSMC code SPARTA~\cite{plimpton2019sparta_software}. The cost of SPARTA increases rapidly as the flow approaches the continuum regime, limiting the range of Knudsen numbers for which direct comparisons are feasible. 
All simulations were performed on the Sugon cluster equipped with Hygon C86 7285 32-core processors operating at 1.2--2.0~GHz. 
In the DIG simulations, the number of DSMC time steps per coupling cycle $N_d$ ranged from 100 to 200, and the maximum number of macroscopic iterations per cycle $N_m$ ranged from 200 to 400, see Fig.~\ref{fig:dig-coupling-cycle}.

The global Knudsen number is defined as
\begin{equation}
 Kn=\frac{\lambda_{\mathrm{mix}}}{L_{\mathrm{ref}}}
 =\frac{\mu_{\mathrm{mix}}}{p_\infty L_{\mathrm{ref}}}
 \sqrt{\frac{\pi k_B T_\infty}{2m_{\mathrm{mix}}}},
 \label{eq:global-kn}
\end{equation}
where $\lambda_{\mathrm{mix}}$ and $m_{\mathrm{mix}}$ are the mean free path and mean molecular mass of the freestream mixture, respectively, and $L_{\mathrm{ref}}$ is the characteristic length of the body. The mixture viscosity $\mu_{\mathrm{mix}}$ is evaluated at the freestream temperature $T_\infty$ using Wilke's mixing rule~\cite{wilke1950viscosity}. The freestream pressure is $p_\infty=n_0k_BT_\infty$, where $n_0$ is the total freestream number density.

\begin{samepage}
Number densities are normalized by $n_0$ for each case. Temperatures are normalized by the same reference temperature $T_{\mathrm{ref}}=273.15~\mathrm{K}$ in all three cases. The reference speed is the most probable speed of nitrogen molecules at $T_{\mathrm{ref}}$, $c_0=\sqrt{2k_BT_{\mathrm{ref}}/m_{\mathrm{N}_2}}=402.75~\mathrm{m/s}$, where $m_{\mathrm{N}_2}=4.65\times10^{-26}~\mathrm{kg}$ is the mass of a nitrogen molecule. The reference mass density and pressure are $m_{\mathrm{N}_2}n_0$ and $p_0=n_0k_BT_{\mathrm{ref}}$, respectively. Heat flux and time are normalized by $p_0c_0$ and $L_{\mathrm{ref}}/c_0$, respectively. In all cases, fully diffuse reflection is assumed at the wall. The wall is non-catalytic, and no charge neutralization is considered upon particle–wall collisions.
\par
\end{samepage}

\subsection{Mach 30 Flow Passing over 2D Cylinder}\label{sec:cylinder}

We investigate hypersonic air flow past a circular cylinder at \(Ma=30\), with Knudsen numbers \(Kn=0.1\) and \(0.04\) based on the cylinder diameter \(L_{\mathrm{ref}}=D\). The freestream comprises \(\mathrm{N}_2\) and \(\mathrm{O}_2\) at mole fractions of \(0.79\) and \(0.21\), with a total number density \(n_0=4.08\times10^{19}~\mathrm{m}^{-3}\) and temperature \(T_\infty=188.3~\mathrm{K}\). The cylinder surface is fixed at \(1000~\mathrm{K}\).

\begin{figure}[!htbp]
\centering
\includegraphics[width=0.3\textwidth,trim={20 20 30 35},clip]{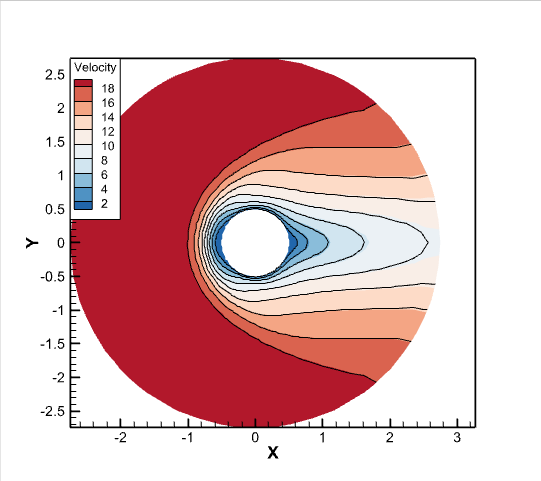}
\includegraphics[width=0.3\textwidth,trim={20 20 30 35},clip]{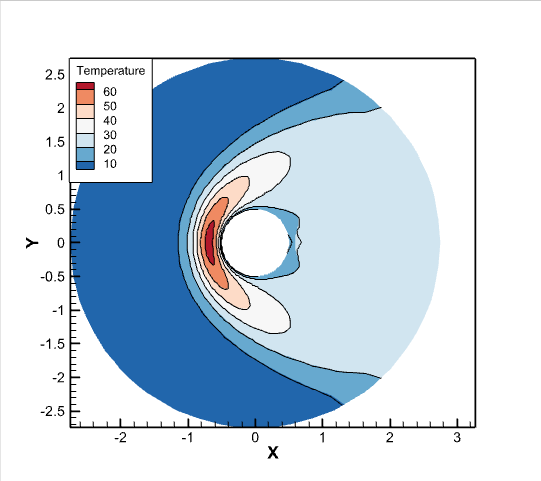}
\includegraphics[width=0.3\textwidth,trim={20 20 30 35},clip]{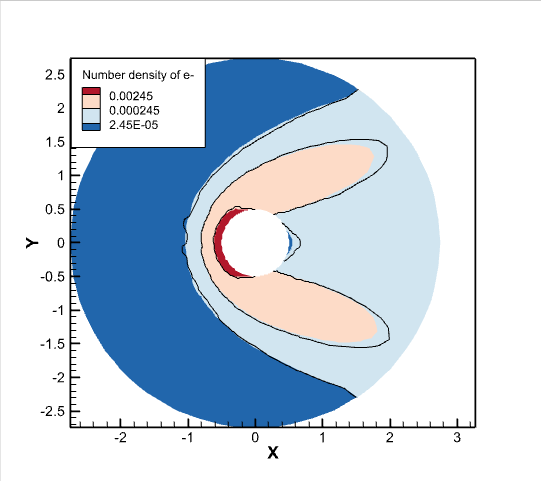}
\includegraphics[width=0.3\textwidth,trim={20 20 30 35},clip]{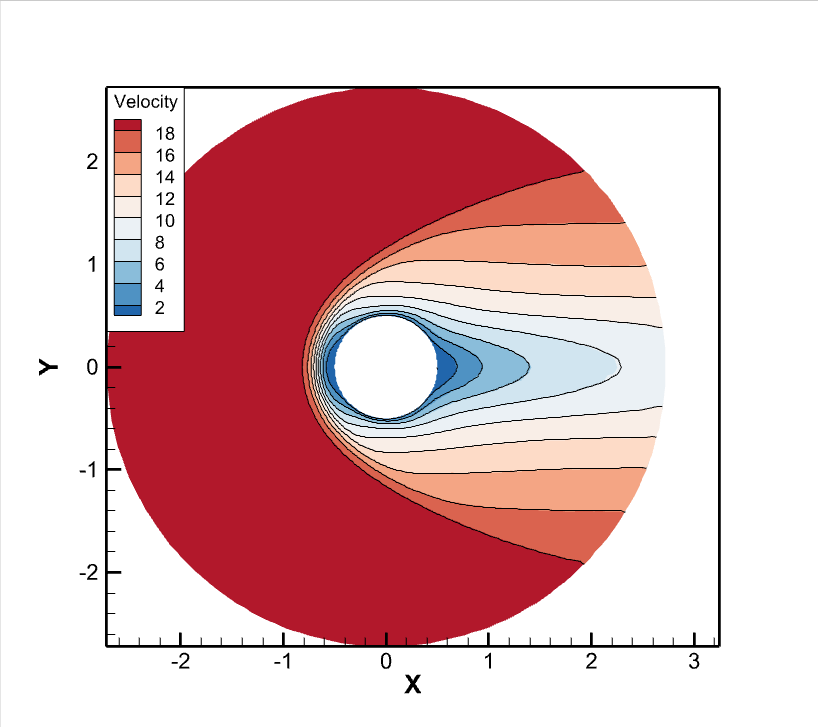}
\includegraphics[width=0.3\textwidth,trim={20 20 30 35},clip]{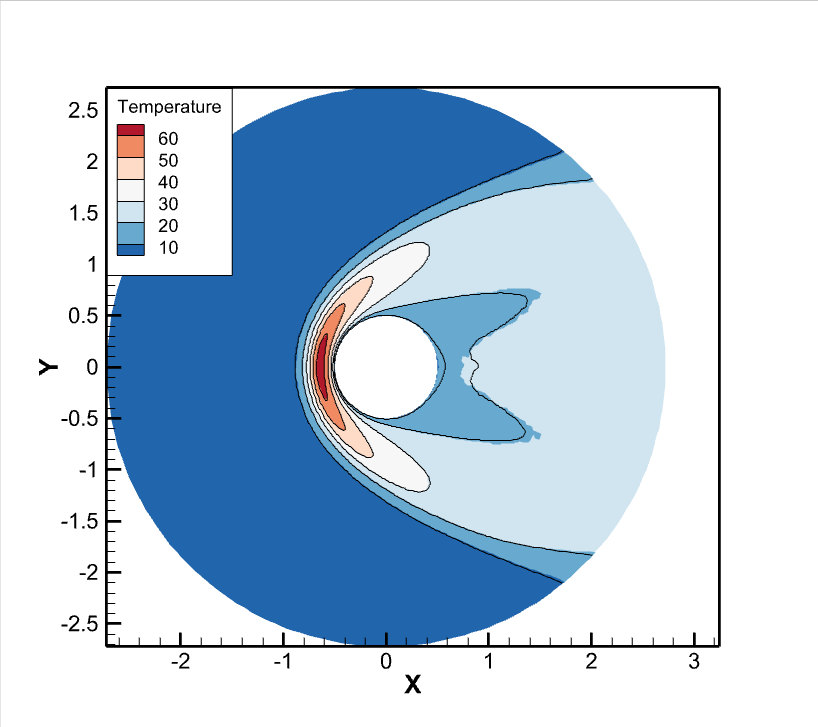}
\includegraphics[width=0.3\textwidth,trim={20 20 30 35},clip]{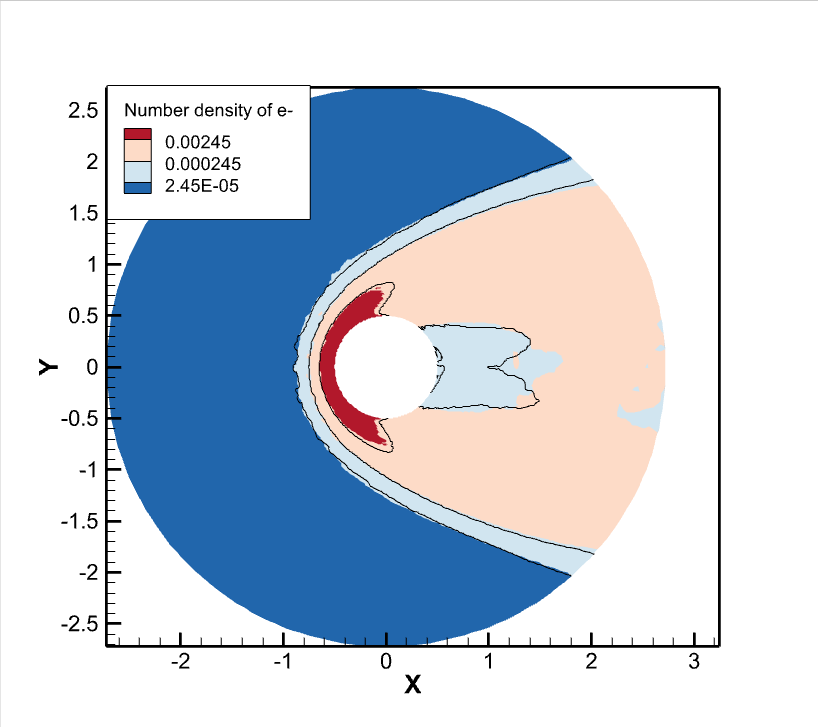}
\caption{Velocity, temperature, and electron density around the cylinder at $Ma=30$ for $Kn=0.1$ (top) and $0.04$ (bottom).}
\label{fig:cylinder-fields}
\end{figure}

Figure~\ref{fig:cylinder-fields} compares velocity, temperature, and electron number density fields predicted by DIG (black lines) and SPARTA (filled contours). The contour level \(n_e/n_0 = 2.45\times10^{-5}\) yields an electron number density of roughly \(10^{15}\).
As $Kn$ decreases from 0.1 to 0.04, the shock standoff distance and shock thickness decrease, while the velocity and temperature gradients across the shock become steeper. At both Knudsen numbers, the close agreement between the velocity and temperature contours shows that DIG accurately captures the shock location and the sharp changes across the shock. The right column shows that DIG also reproduces the electron number density distribution on the windward side and in the wake. Both methods predict that the region of high electron density extends farther around the cylinder on either side of the stagnation point at the lower $Kn$.

\begin{figure}[!htbp]
\centering
\includegraphics[width=0.3\textwidth,trim={20 20 30 35},clip]{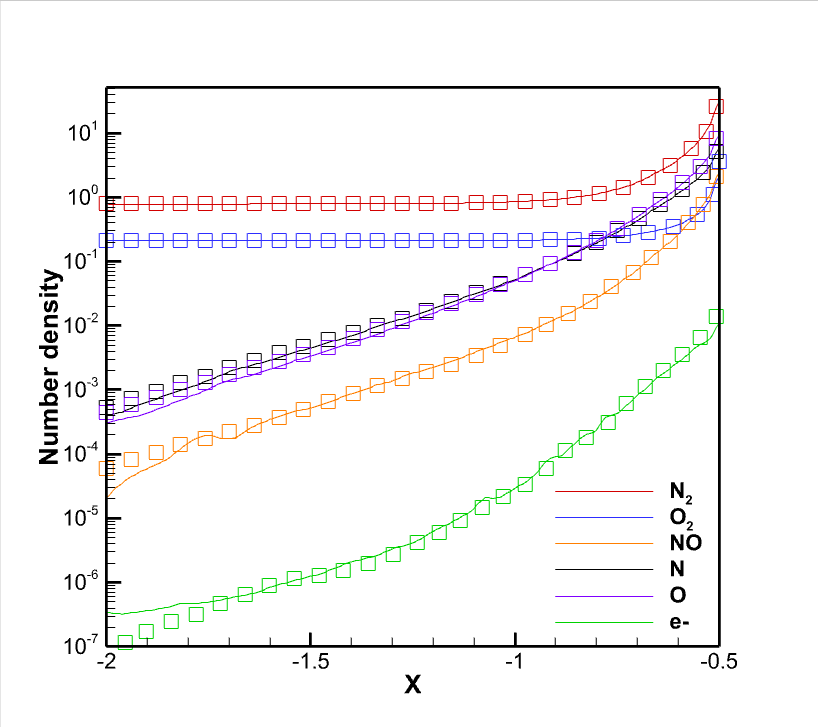}
\includegraphics[width=0.3\textwidth,trim={20 20 30 35},clip]{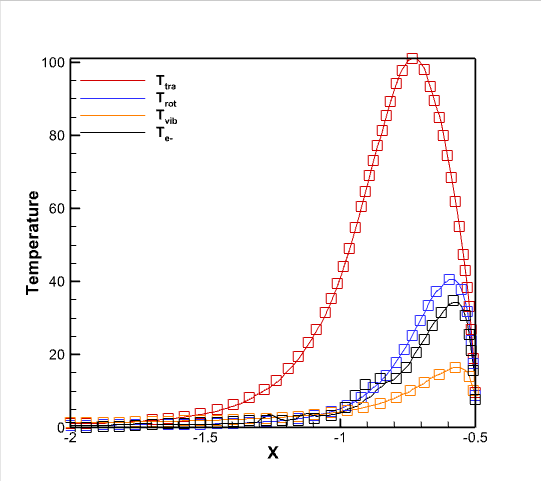}
\includegraphics[width=0.3\textwidth,trim={20 20 30 35},clip]{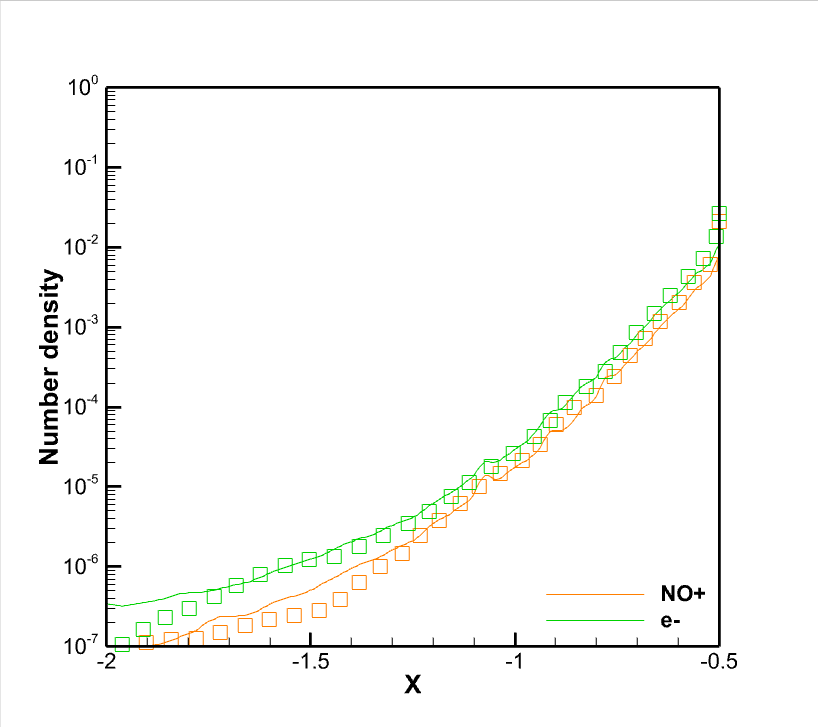}
\includegraphics[width=0.3\textwidth,trim={20 20 30 35},clip]{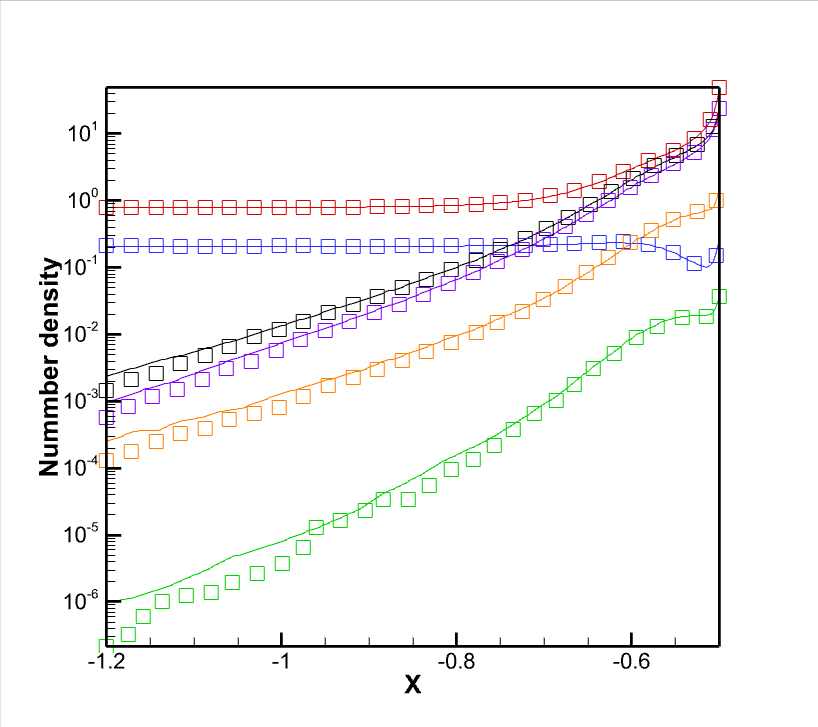}
\includegraphics[width=0.3\textwidth,trim={20 20 30 35},clip]{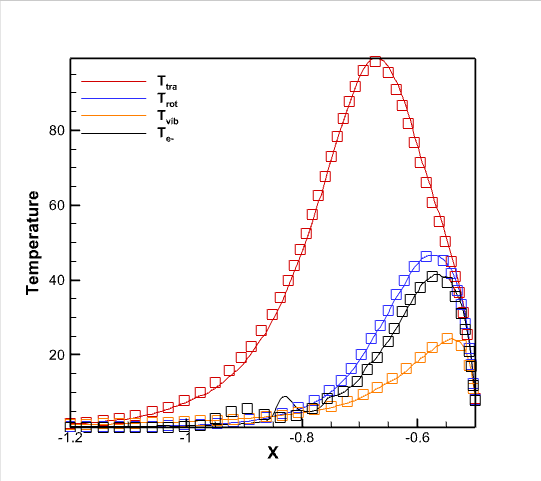}
\includegraphics[width=0.3\textwidth,trim={20 20 30 35},clip]{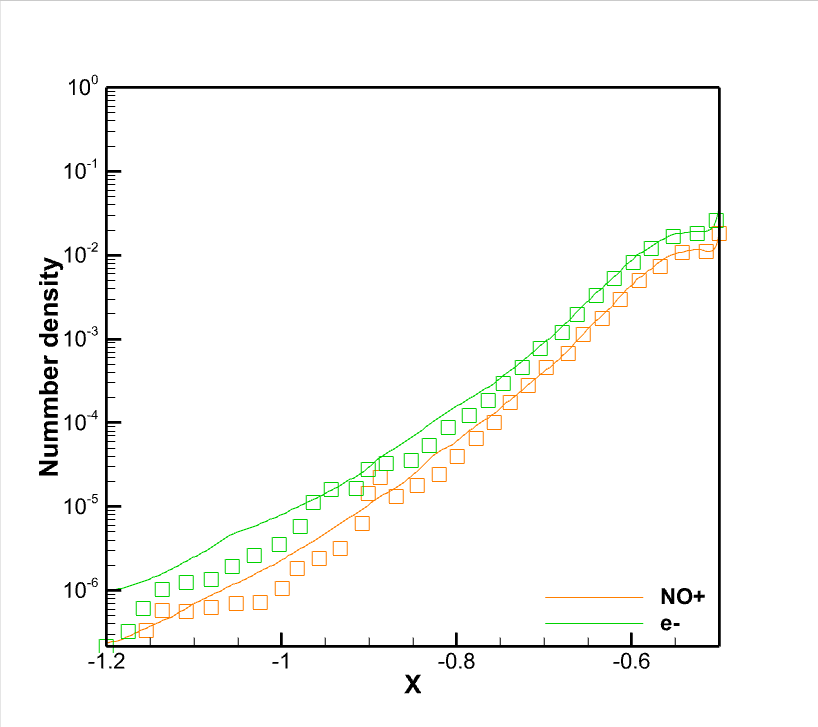}
\caption{Stagnation-line profiles at $Ma=30$ for $Kn=0.1$ (top) and $0.04$ (bottom). }
\label{fig:cylinder-profiles}
\end{figure}

Figure~\ref{fig:cylinder-profiles} further compares the species number densities and temperature profiles predicted by DIG and SPARTA along the stagnation line. 
The columns show, from left to right, the number densities of the five neutral species and electrons, the translational, rotational, vibrational, and electron temperatures, and the number densities of $\mathrm{NO}^{+}$ and electrons.
Sharp heating across the shock drives the dissociation of \(\mathrm{N}_2\) and \(\mathrm{O}_2\) and the production of \(\mathrm{NO}\). As Kn decreases from \(0.1\) to \(0.04\), the collision frequency rises, and \(\mathrm{O}_2\) dissociation becomes more substantial. At \(Kn=0.04\), the \(\mathrm{O}_2\) number density near the wall drops below its freestream value, even in the presence of strong shock compression. DIG and SPARTA show good agreement for all five neutral species. Due to the finite relaxation rates of internal energy modes, the translational temperature peaks inside the shock, whereas the rotational and vibrational temperature maxima lie closer to the wall. Reducing Kn leaves the peak translational temperature nearly unchanged but raises the peak rotational, vibrational, and electron temperatures, consistent with enhanced energy transfer. Even though the macroscopic synthetic framework adopts a single temperature formulation, DIG faithfully recovers the four temperature profiles and their peak positions obtained from SPARTA. The \(\mathrm{N}\) and \(\mathrm{O}\) atoms generated by dissociation participate in associative ionization to yield \(\mathrm{NO}^{+}\) and electrons. For both Knudsen numbers, the electron number density increases by more than four orders of magnitude along the stagnation line. Despite the low abundance of electrons and \(\mathrm{NO}^{+}\), DIG correctly captures the growth of their number densities and their near-wall spatial distributions.

\begin{figure}[!t]
\centering
\includegraphics[width=0.35\textwidth,trim={20 20 30 35},clip]{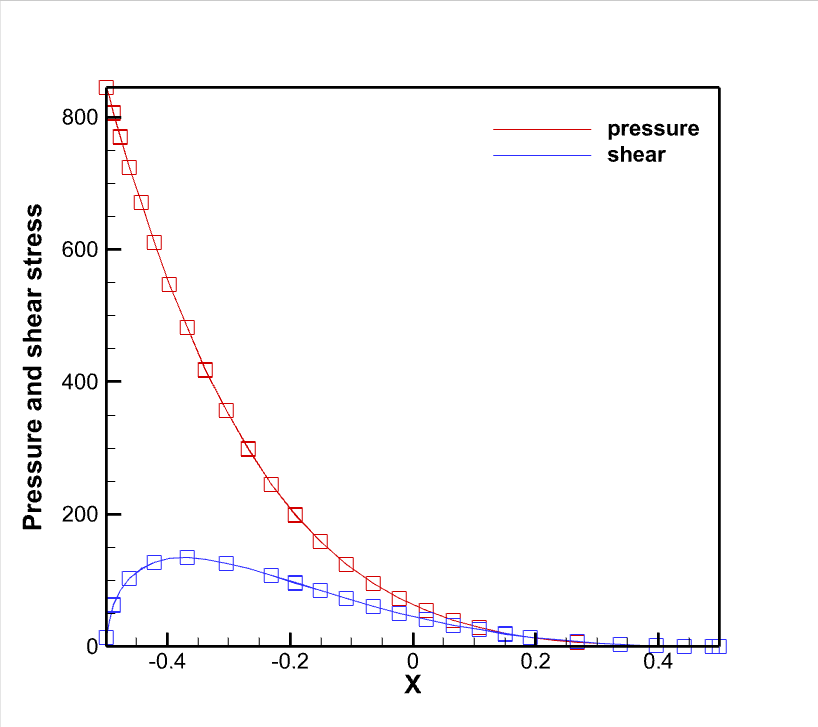}
\includegraphics[width=0.35\textwidth,trim={20 20 30 35},clip]{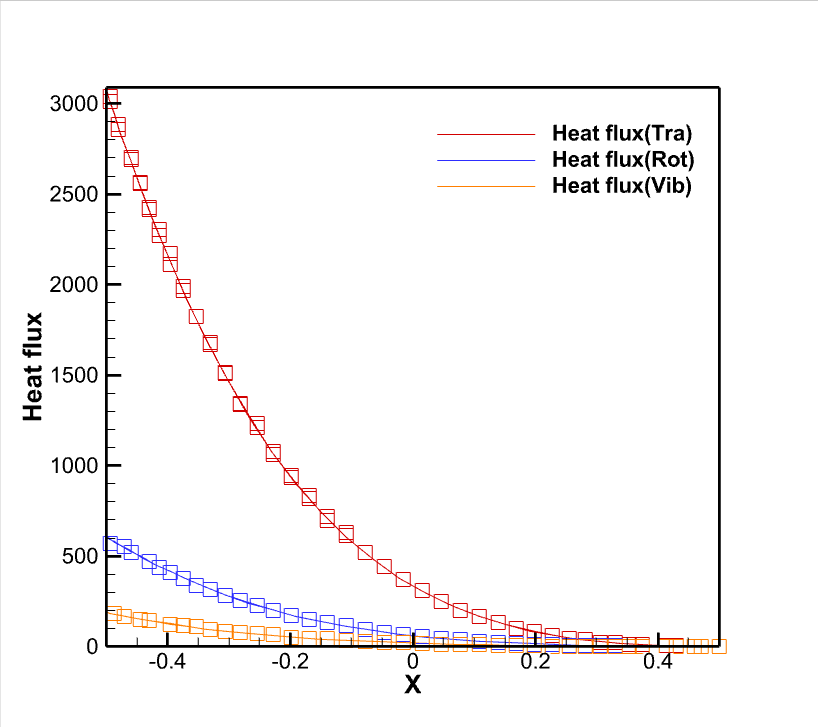}\\
\includegraphics[width=0.35\textwidth,trim={20 20 30 35},clip]{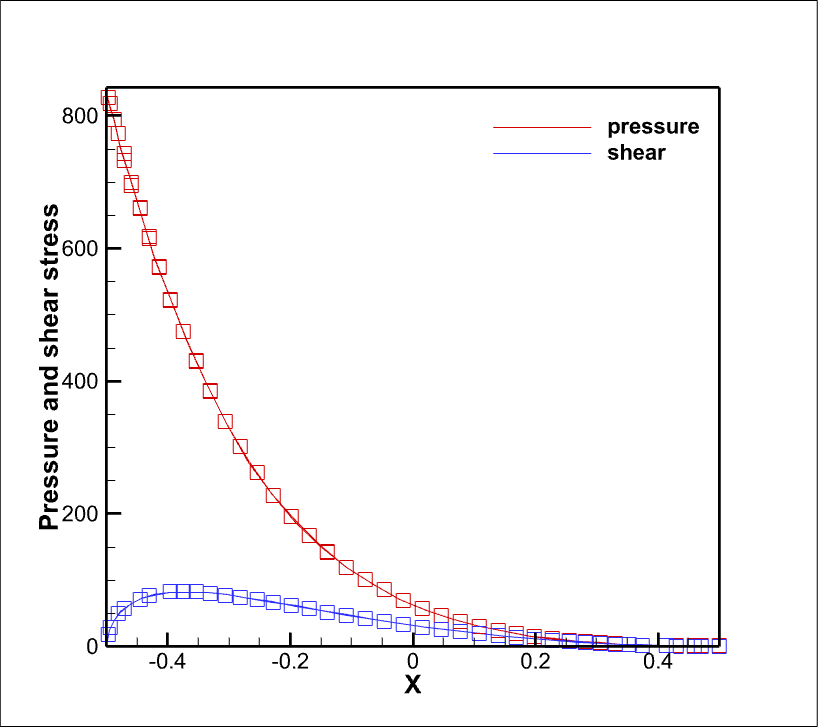}
\includegraphics[width=0.35\textwidth,trim={20 20 30 35},clip]{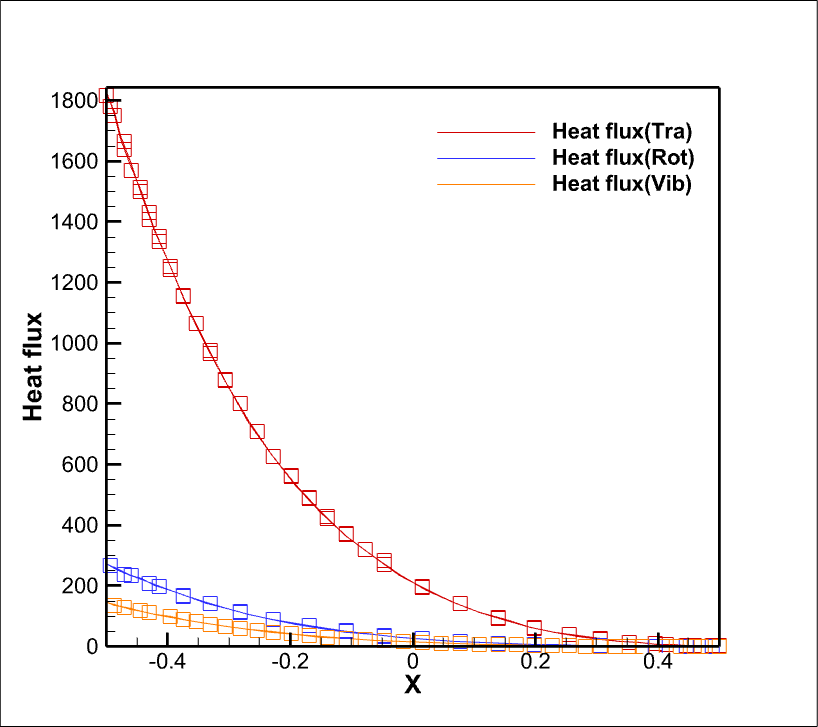}
\caption{Surface pressure and shear stress (left) and translational, rotational, and vibrational heat fluxes (right) on the cylinder at $Ma=30$. The top and bottom rows correspond to $Kn=0.1$ and $0.04$, respectively.}
\label{fig:cylinder-wall}
\end{figure}

Figure~\ref{fig:cylinder-wall} compares the surface distributions of pressure, shear stress, and heat flux predicted by DIG and SPARTA. Both pressure and heat flux reach their maxima at the stagnation point, where the shear stress vanishes. Along the surface, the shear stress first increases and then decreases towards the rear of the cylinder. At both Knudsen numbers, the translational mode contributes most to the wall heat flux, followed by the rotational and vibrational modes. As $Kn$ decreases from 0.1 to 0.04, the surface pressure changes little, whereas the heat flux at the stagnation point decreases appreciably. The close agreement between DIG and SPARTA in the pressure, shear stress, and all three heat flux components at both Knudsen numbers indicates that DIG accurately predicts aerodynamic loads and surface heating in these weakly ionized hypersonic flows.

Table~\ref{tab:cylinder-cost} compares the computational costs of DIG and SPARTA. Note that  SPARTA uses 128 cores and adaptive mesh refinement, while the in-house DIG solver uses 64 cores; the reported step counts and costs exclude the initialization of the flow field in both methods;  total steps count particle time steps. 
The initial flow field is obtained by solving the NS equations for DIG and by running DSMC for SPARTA. For both methods, sampling, step counting, and timing start after initialization. DIG uses the same grid of 4800 cells at both Knudsen numbers, with a first cell height of approximately $0.0025D$ at the wall. To maintain accuracy, SPARTA uses smaller time steps than DIG. At $Kn=0.1$, DIG uses a time step of $1.7\times10^{-6}~\mathrm{s}$, four times that of SPARTA. At $Kn=0.04$, the time steps in SPARTA and DIG are $5.0\times10^{-8}$ and $1.09912\times10^{-6}~\mathrm{s}$, respectively.

At $Kn=0.1$, SPARTA uses 89,062 cells and 11.6 million
simulated particles, whereas DIG uses only 4800 cells
and 3.1 million particles. DIG requires 2000 time steps
to reach the steady state, followed by 3000 steps for
statistical sampling. In comparison, SPARTA requires
5000 time steps to complete the adaptive mesh refinement
and reach the steady state, followed by 4000 sampling
steps. Consequently, the total computational cost
decreases from 79.2 core-hours for SPARTA to 9.3
core-hours for DIG, giving a speedup of about 8.5.
As $Kn$ decreases to 0.04, the number of cells in the
adaptive grid of SPARTA increases to 521,026, and the
number of simulated particles reaches 133.7 million.
In contrast, DIG uses the same grid with only
6.3 million simulated particles. Compared with SPARTA,
DIG requires considerably fewer time steps both to
reach the steady state and to perform statistical
sampling, achieving an overall speedup of about 18.3.

\begin{table}[!t]
  \centering
  \caption{Computational costs of SPARTA and DIG for hypersonic air flow past a cylinder.}
  \label{tab:cylinder-cost}
  \small
  \setlength{\tabcolsep}{2.5pt}
  \begin{tabular}{@{}c c c c c c c c cc cc@{}}
    \hline
    Ma & Kn & Method & $N_{\mathrm{cell}}$ & $N_{\mathrm{particle}}$
       & $W_r$ & Total steps & \shortstack{Total cost\\(core$\cdot$h)}
       & \multicolumn{2}{c}{Transient stage}
       & \multicolumn{2}{c}{Steady stage} \\
    \cline{9-10}\cline{11-12}
       & & & & & & & & Steps & Core$\cdot$h & Steps & Core$\cdot$h \\
    \hline
    30 & 0.1  & SPARTA & 89,062  & 11,573,625  & 0.001 & 9,000  & 79.2   & 5,000  & 28.2 & 4,000  & 51.1  \\
       &      & DIG    & 4,800   & 3,067,176   & 0.01  & 5,000  & 9.3     & 2,000  & 4.3   & 3,000  & 5.0   \\
    \cline{1-12}
    30 & 0.04 & SPARTA & 521,026 & 133,686,891 & 0.001 & 43,000 & 1,288.5 & 28,000 & 489.7 & 15,000 & 798.8 \\
       &      & DIG    & 4,800   & 6,287,174   & 0.01  & 10,000 & 70.3    & 3,000  & 28.2  & 7,000  & 42.1  \\
    \hline
  \end{tabular}
\end{table}

\subsection{Mach 30 Flow Passing over Sphere}\label{sec:case1}

To further assess the accuracy and efficiency of DIG in three dimensions, we consider weakly ionized hypersonic air flow past a sphere at altitudes of 101 and 92~km. The sphere diameter $D=1~\mathrm{m}$ is taken as the reference length $L_{\mathrm{ref}}$. At both altitudes, the freestream Mach number is 30 and the sphere surface is maintained at $1000~\mathrm{K}$. As in the cylinder case, the freestream mole fractions of $\mathrm{N}_2$ and $\mathrm{O}_2$ are 0.79 and 0.21, respectively. At 101~km, the freestream number density and temperature are $n_0=1.03\times10^{19}~\mathrm{m}^{-3}$ and $T_\infty=196.9~\mathrm{K}$, respectively. At 92~km, the corresponding values are $4.08\times10^{19}~\mathrm{m}^{-3}$ and $188.3~\mathrm{K}$. Equation~\eqref{eq:global-kn} gives $Kn=0.143$ at 101~km and $Kn=0.0357$ at 92~km. 

Owing to the axial symmetry of the flow, SPARTA employs a 2D axisymmetric model, whereas DIG simulates the flow
in three dimensions. SPARTA uses adaptive mesh refinement,
while DIG employs the same 3D grid at both altitudes.
The first cell layer adjacent to the sphere is
approximately $0.002D$ thick, and the radial grid
spacing in the outer part of the computational domain
exceeds one third of the freestream mean free path.

\begin{figure}[h]
\centering
\includegraphics[width=0.3\textwidth]{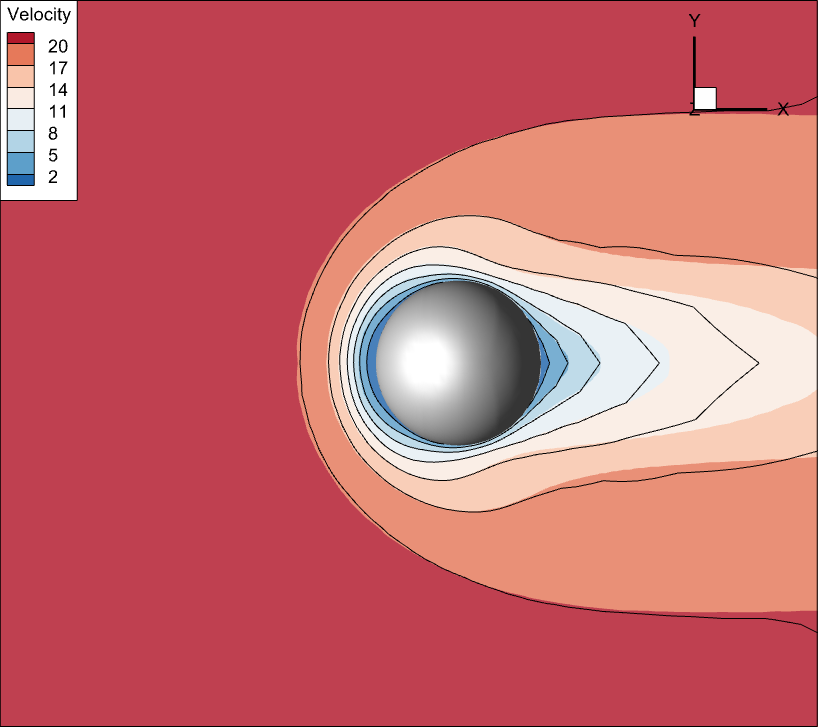}
\includegraphics[width=0.3\textwidth]{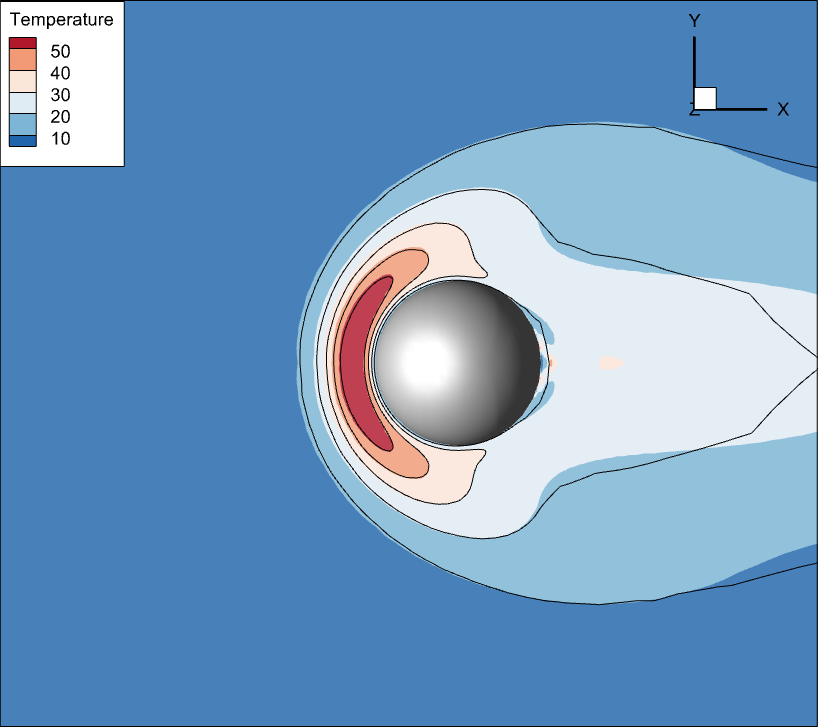}
\includegraphics[width=0.3\textwidth]{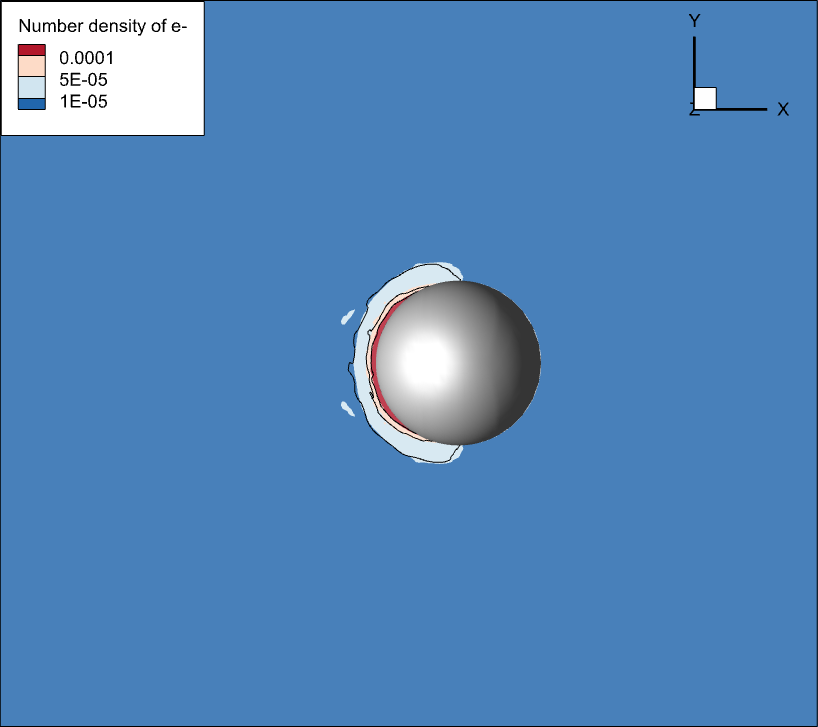}
\includegraphics[width=0.3\textwidth]{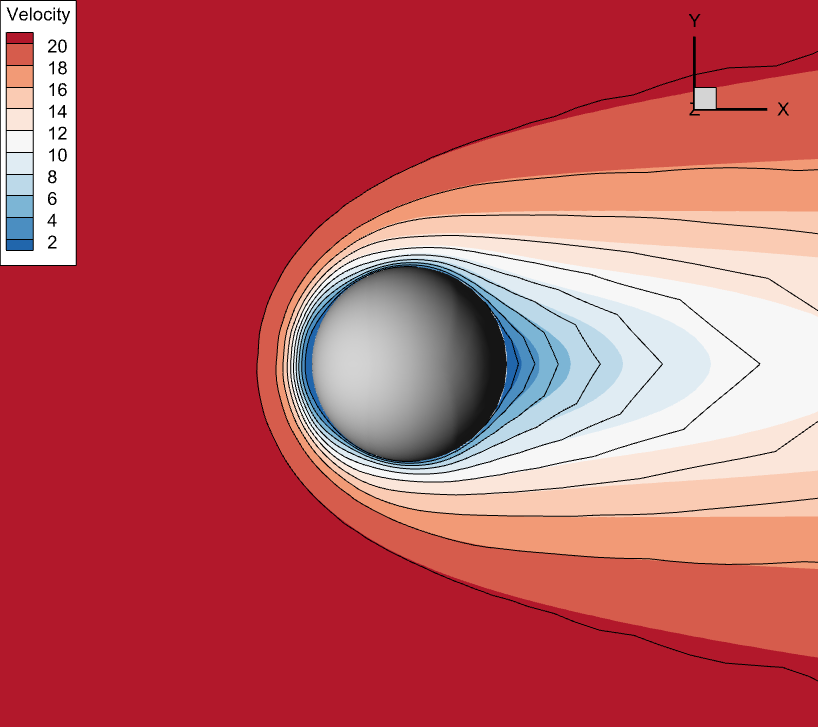}
\includegraphics[width=0.3\textwidth]{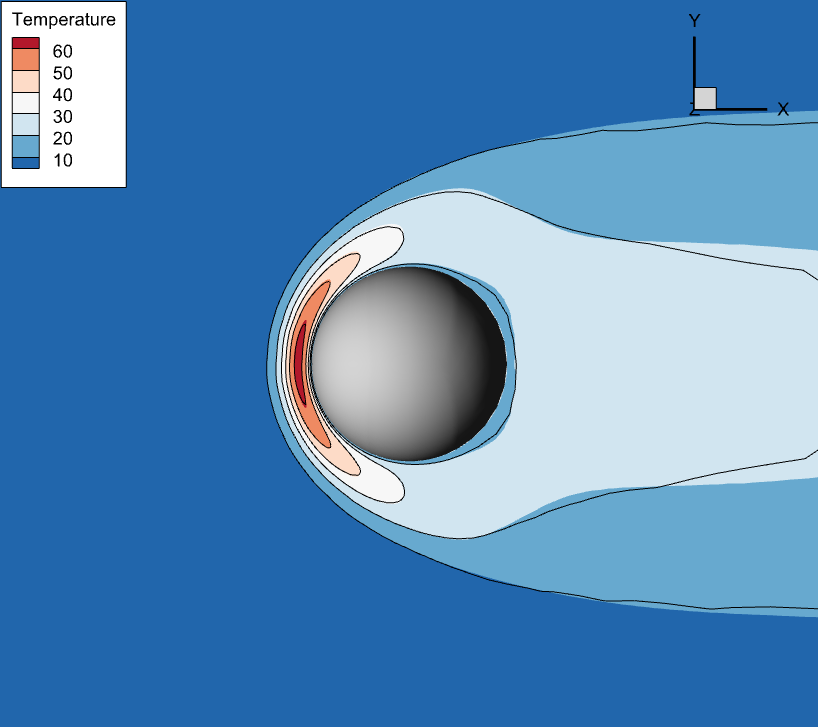}
\includegraphics[width=0.3\textwidth]{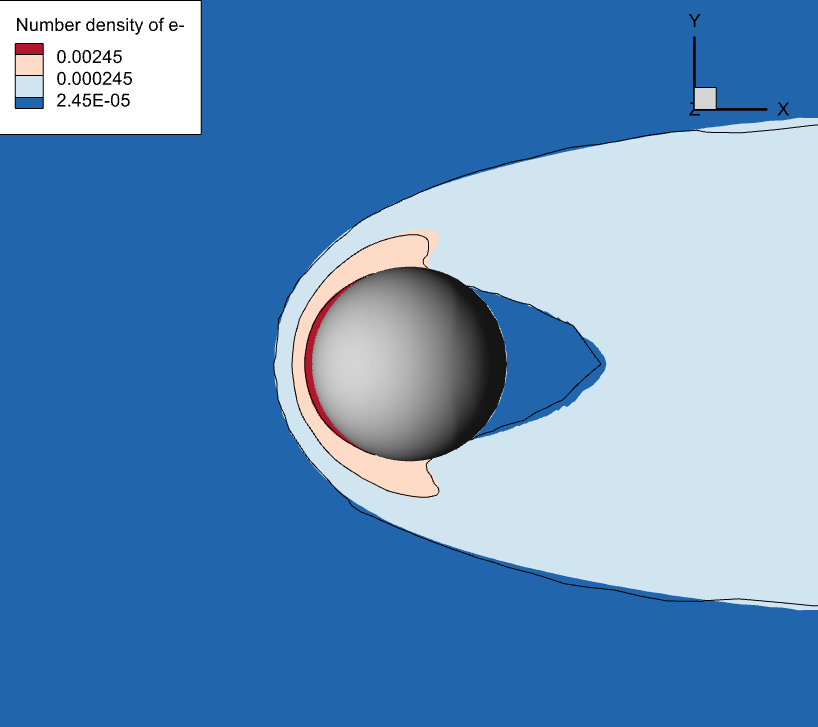}
\caption{Velocity, temperature, and electron number density (left to right) for flow past a sphere at $Ma=30$ and altitudes of 101~km (top) and 92~km (bottom).}
\label{fig:sphere-fields}
\end{figure}

Figure~\ref{fig:sphere-fields} compares the velocity, temperature, and electron number density fields in the $z=0$ plane of the 3D DIG simulations (black lines) with the axisymmetric SPARTA results (filled contours) at altitudes of 101 and 92~km. At both altitudes, the velocity and temperature contours agree closely, particularly across the bow shock, where the gradients are steep. As the altitude decreases from 101 to 92~km, the bow shock moves closer to the sphere and becomes thinner, and the high-temperature region is more closely confined to the windward surface. DIG captures these changes well. The electron number density contours also agree well in the shock layer and the wake. In particular, DIG captures the extension of the region of high electron density along both sides of the sphere at the lower altitude. These results show that 3D DIG accurately captures the main features of weakly ionized hypersonic flow past a sphere.

\begin{figure}[!tp]
\centering
\includegraphics[width=0.3\textwidth,trim={20 20 30 35},clip]{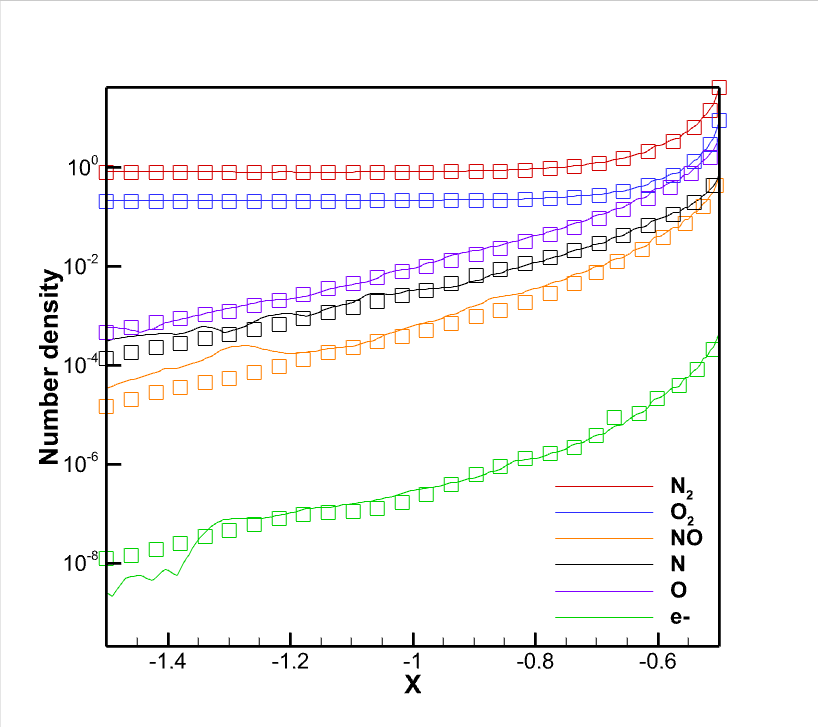}
\includegraphics[width=0.3\textwidth,trim={20 20 30 35},clip]{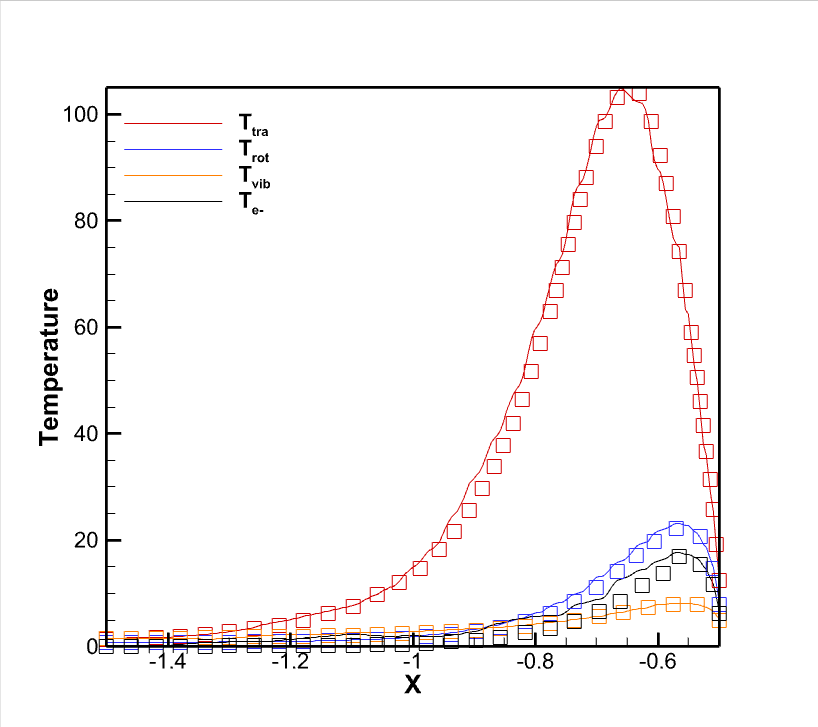}
\includegraphics[width=0.3\textwidth,trim={20 20 30 35},clip]{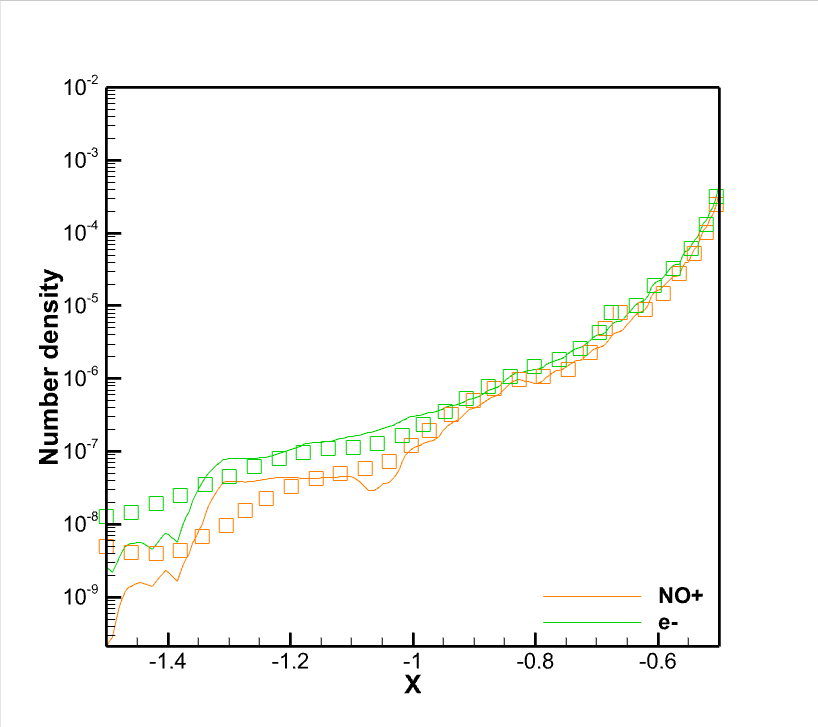}
\includegraphics[width=0.3\textwidth,trim={20 20 30 35},clip]{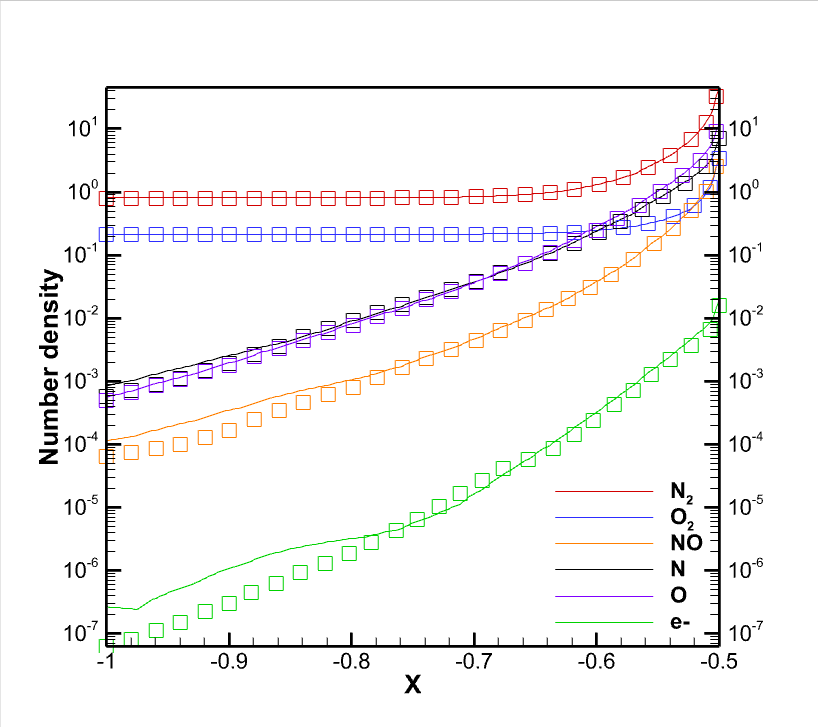}
\includegraphics[width=0.3\textwidth,trim={20 20 30 35},clip]{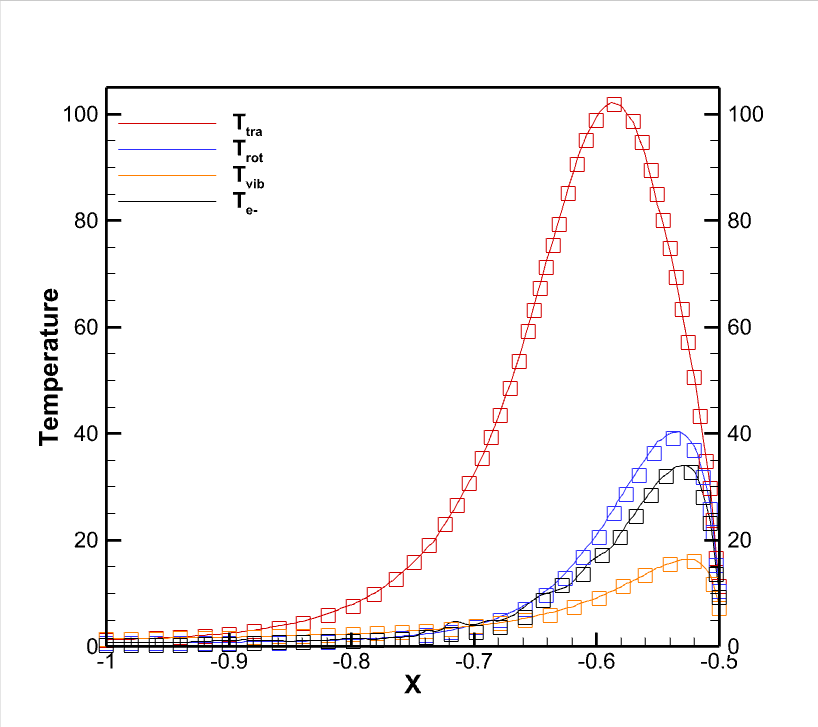}
\includegraphics[width=0.3\textwidth,trim={20 20 30 35},clip]{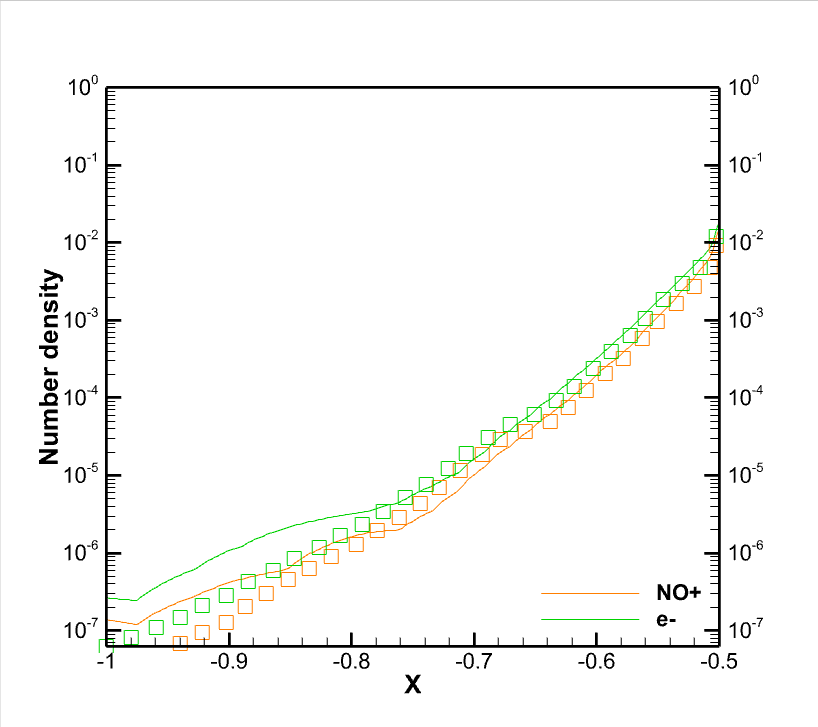}
\caption{Stagnation-line profiles for the sphere at $Ma=30$ and altitudes of 101~km (top) and 92~km (bottom).}
\label{fig:sphere-profiles}
\end{figure}

\begin{figure}[!t]
\centering
\includegraphics[width=0.35\textwidth,trim={20 20 30 35},clip]{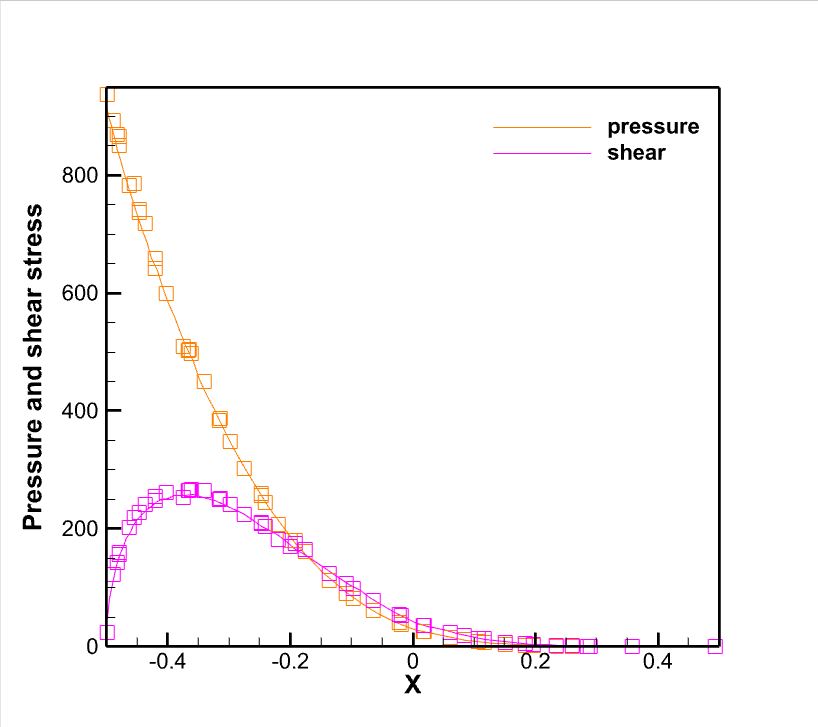}
\includegraphics[width=0.35\textwidth,trim={20 20 30 35},clip]{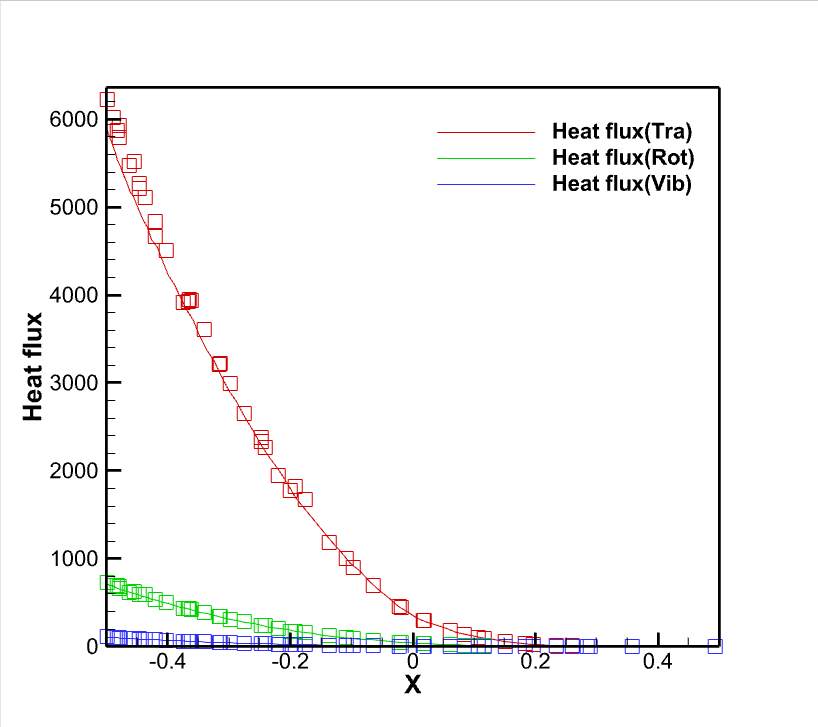}\\
\includegraphics[width=0.35\textwidth,trim={20 20 30 35},clip]{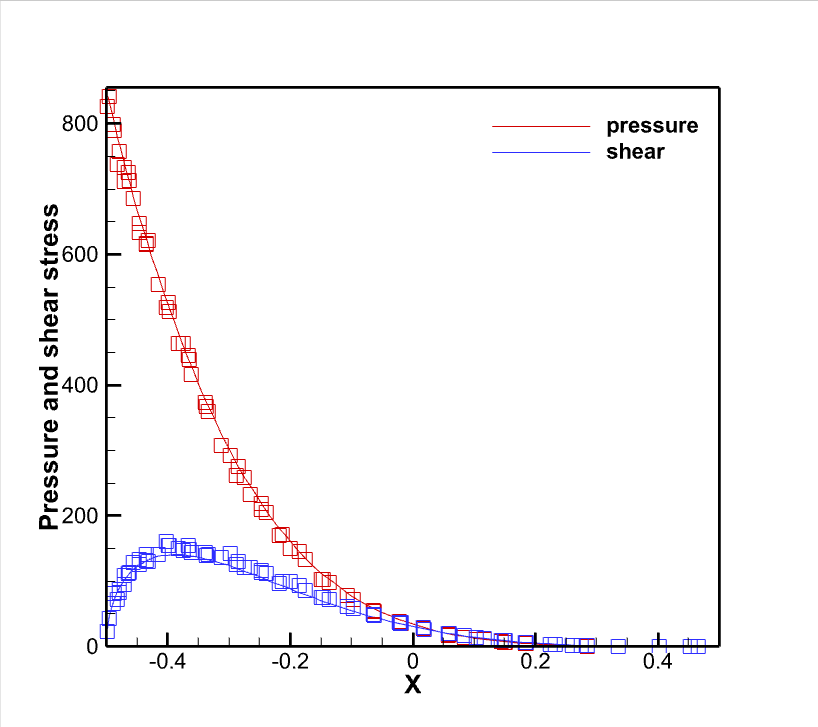}
\includegraphics[width=0.35\textwidth,trim={20 20 30 35},clip]{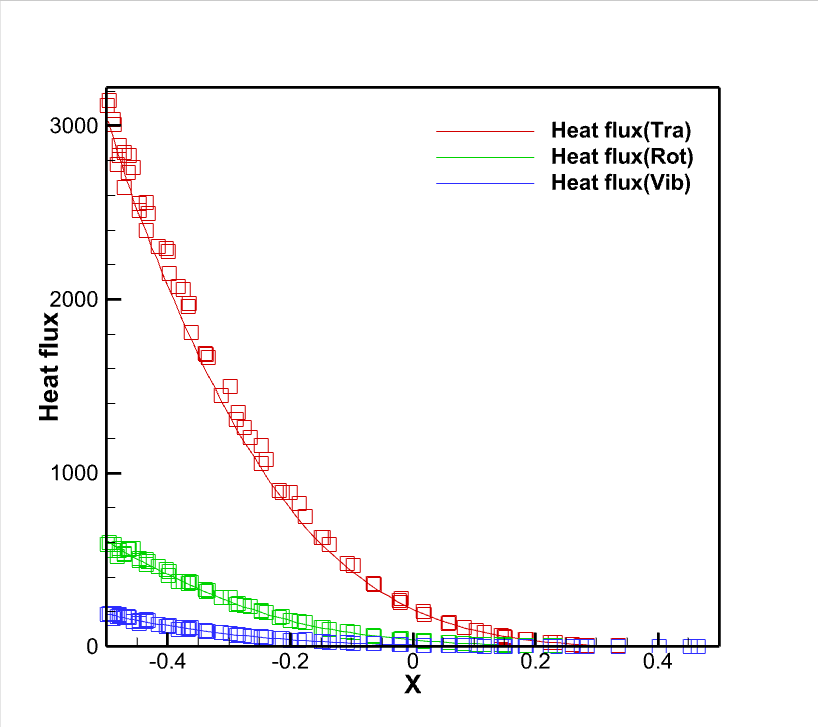}
\caption{Surface pressure and shear stress (left) and translational, rotational, and vibrational heat fluxes (right) on the sphere at $Ma=30$ and altitudes of 101~km (top) and 92~km (bottom).}
\label{fig:sphere-wall}
\end{figure}

Figure~\ref{fig:sphere-profiles} compares the stagnation-line profiles predicted by 3D DIG and axisymmetric SPARTA.  From left to right, the panels show neutral species and electron densities, mode and electron temperatures, and electron and $\mathrm{NO}^{+}$ densities. Number densities are normalized by the respective freestream values $n_0$ and temperatures by $T_{\mathrm{ref}}$.
The two methods agree well overall for the five neutral species. As the altitude decreases from 101 to 92~km, the ratio of atomic to molecular oxygen number densities near the wall increases markedly, indicating stronger dissociation of $\mathrm{O}_2$. At both altitudes, the translational temperature peaks farther upstream than the rotational, vibrational, and electron temperatures. Both methods predict that the peak translational temperature remains close to $100T_{\mathrm{ref}}$ as the altitude decreases, whereas the other three peak temperatures increase. In particular, the peak electron temperature rises from about $18T_{\mathrm{ref}}$ to $34T_{\mathrm{ref}}$. The effect of altitude is most pronounced for the charged species. Near the wall, $n_e/n_0$ increases from approximately $3\times10^{-4}$ at 101~km to $10^{-2}$ at 92~km. 3D DIG accurately predicts both the rise in electron and $\mathrm{NO}^{+}$ number densities towards the stagnation point and their near-wall values. As shown in Fig.~\ref{fig:sphere-wall}, 3D DIG and axisymmetric SPARTA agree well at both altitudes in their predictions of surface pressure, shear stress, and the translational, rotational, and vibrational heat fluxes over the sphere.

Table~\ref{tab:sphere-cost} compares the computational costs of 3D DIG and 2D axisymmetric SPARTA.
Both methods use 640 cores. At each altitude, the two methods employ the same time step and start from uniform freestream conditions.
At 101~km, although 3D DIG uses more cells than
2D axisymmetric SPARTA, it requires fewer time steps
to reach the steady state, with a slightly lower
computational cost during this stage. However, owing
to the higher cost of steady-state sampling, the
total cost of DIG is 257.0 core-hours, compared with
142.3 core-hours for SPARTA. As the altitude decreases
from 101 to 92~km, the freestream number density
increases and the Knudsen number decreases, making
the computational advantage of DIG more pronounced.
Compared with SPARTA, DIG reduces the computational
costs of the transient and steady stages by 74.8\%
and 51.3\%, respectively. Despite simulating the flow
in three dimensions, DIG requires only 266.6 core-hours,
compared with 810.3 core-hours for 2D axisymmetric
SPARTA, saving 543.7 core-hours and reducing the
computational cost by approximately two thirds.

\begin{table}[!t]
  \centering
\caption{Computational costs of axisymmetric SPARTA and 3D DIG for hypersonic air flow past a sphere.}
  \label{tab:sphere-cost}
  \small
  \setlength{\tabcolsep}{2.5pt}
  \begin{tabular}{@{}c c c c c c c c cc cc@{}}
    \hline
    Ma & Altitude (km) & Method & $N_{\mathrm{cell}}$ & $N_{\mathrm{particle}}$
       & $W_r$ & Total steps & \shortstack{Total cost\\(core$\cdot$h)}
       & \multicolumn{2}{c}{Transient stage} & \multicolumn{2}{c}{Steady stage} \\
    \cline{9-10}\cline{11-12}
       & & & & & & & & Steps & Core$\cdot$h & Steps & Core$\cdot$h \\
    \hline
    30 & 101 & SPARTA & 15,944 & 16,388,406 & 0.001 & 14,000 & 142.3 & 10,000 & 78.4  & 4,000 & 63.9  \\
       &     & DIG    & 74,400 & 15,068,069 & 0.001 & 5,000  & 257.0 & 2,000  & 67.6  & 3,000 & 189.4 \\
    \cline{1-12}
    30 & 92  & SPARTA & 90,533 & 56,505,921 & 0.01  & 18,000 & 810.3 & 14,000 & 544.7 & 4,000 & 265.6 \\
       &     & DIG    & 74,400 & 15,501,945 & 0.001 & 5,000  & 266.6 & 3,000  & 137.2 & 2,000 & 129.4 \\
    \hline
  \end{tabular}
\end{table}

\subsection{Mach 40 flow passing over X-38 vehicle}\label{sec:case2}

Finally, we apply DIG to $Ma=40$ air flow past the X-38 vehicle at an angle of attack of $30^\circ$. The freestream number density and temperature are $n_0=4.08\times10^{19}~\mathrm{m}^{-3}$ and $T_\infty=188.3~\mathrm{K}$, respectively. The vehicle surface is maintained at $1000~\mathrm{K}$. With the freestream conditions fixed, increasing $L_{\mathrm{ref}}$ from $0.358$ to $1.79~\mathrm{m}$ reduces $Kn$ from $0.1$ to $0.02$. 
DIG uses the same grid of 238,484 cells at both Knudsen numbers, with a first cell height of $0.001L_{\mathrm{ref}}$ at the wall. At $Kn=0.1$, SPARTA uses the same computational domain as DIG and employs adaptive mesh refinement. Both methods use a time step of $9.3864\times10^{-8}~\mathrm{s}$ at $Kn=0.1$. At $Kn=0.02$, DIG uses a time step of $4.6932\times10^{-7}~\mathrm{s}$.

\begin{figure}[!th]
\centering
\captionsetup[subfigure]{skip=1pt}
\makebox[.46\linewidth]{$Kn=0.1$}\quad
\makebox[.46\linewidth]{$Kn=0.02$}\par\smallskip
\includegraphics[width=.60\linewidth]{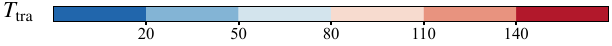}\par
\subcaptionbox{}{\includegraphics[width=.4\linewidth]{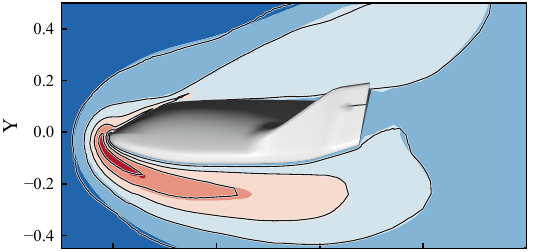}}\quad
\subcaptionbox{}{\includegraphics[width=.4\linewidth]{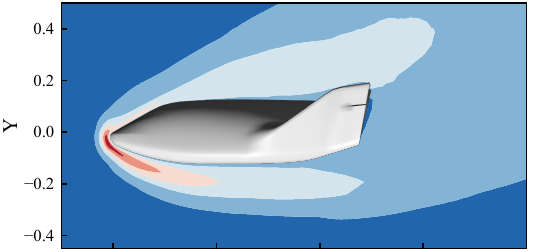}}\par\smallskip
\includegraphics[width=.60\linewidth]{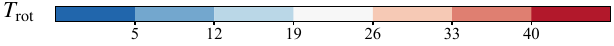}\par
\subcaptionbox{}{\includegraphics[width=.4\linewidth]{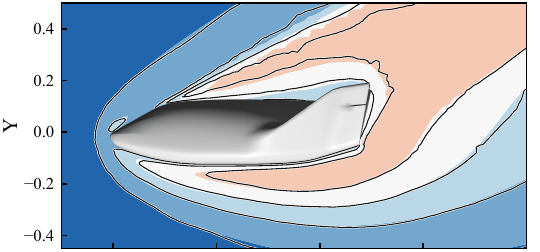}}\quad
\subcaptionbox{}{\includegraphics[width=.4\linewidth]{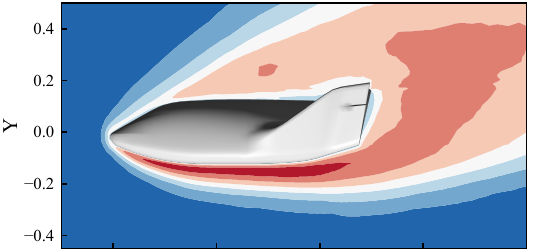}}\par\smallskip
\includegraphics[width=.60\linewidth]{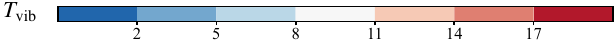}\par
\subcaptionbox{}{\includegraphics[width=.4\linewidth]{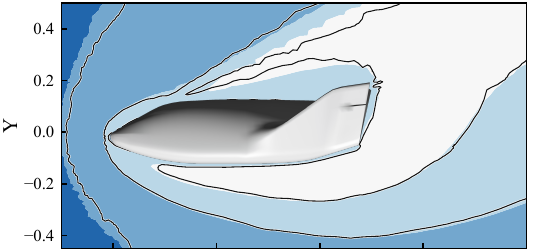}}\quad
\subcaptionbox{}{\includegraphics[width=.4\linewidth]{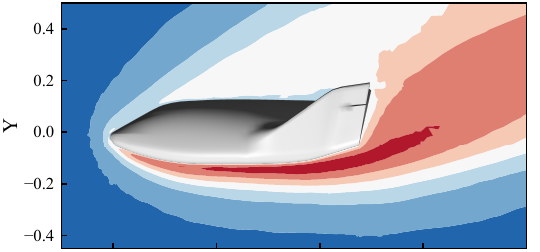}}\par\smallskip
\includegraphics[width=.60\linewidth]{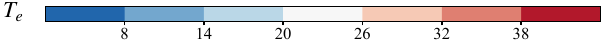}\par
\subcaptionbox{}{\includegraphics[width=.4\linewidth]{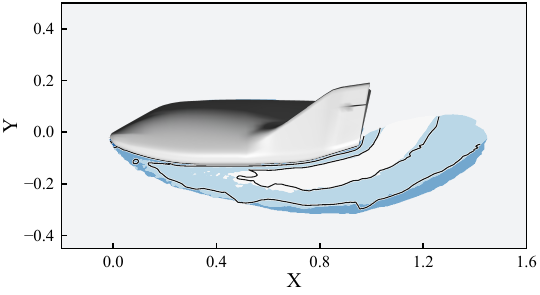}}\quad
\subcaptionbox{}{\includegraphics[width=.4\linewidth]{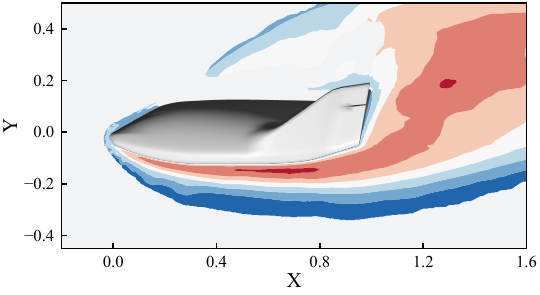}}
\caption{Translational, rotational, vibrational, and electron temperatures (top to bottom) in the $Z=0$ plane of the X-38 vehicle at $Ma=40$. Electron temperatures are shown only where $n_e/n_0\geq 2.45\times10^{-5}$.}
\label{fig:x38-temperature}
\end{figure}

Figure~\ref{fig:x38-temperature} compares the temperatures in the symmetry plane of the X-38 vehicle. 
At $Kn=0.1$ (left column), the DIG black contours follow the boundaries of the colored SPARTA temperature bands near the nose and along the windward surface. As $Kn$ decreases to 0.02 (right column), due to the prohibitively high computational cost of a SPARTA simulation, only the DIG results are shown; the shock layer becomes thinner relative to $L_{\mathrm{ref}}$, and the high-temperature region near the nose moves closer to the surface. The regions of high rotational, vibrational, and electron temperatures extend farther into the wake.

\begin{figure}[!th]
\centering
$n_e/n_0$\quad\raisebox{-.5ex}{\includegraphics[width=.5\linewidth]{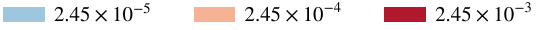}}\par
\subcaptionbox{DIG, $Kn=0.1$}{\includegraphics[width=.4\linewidth]{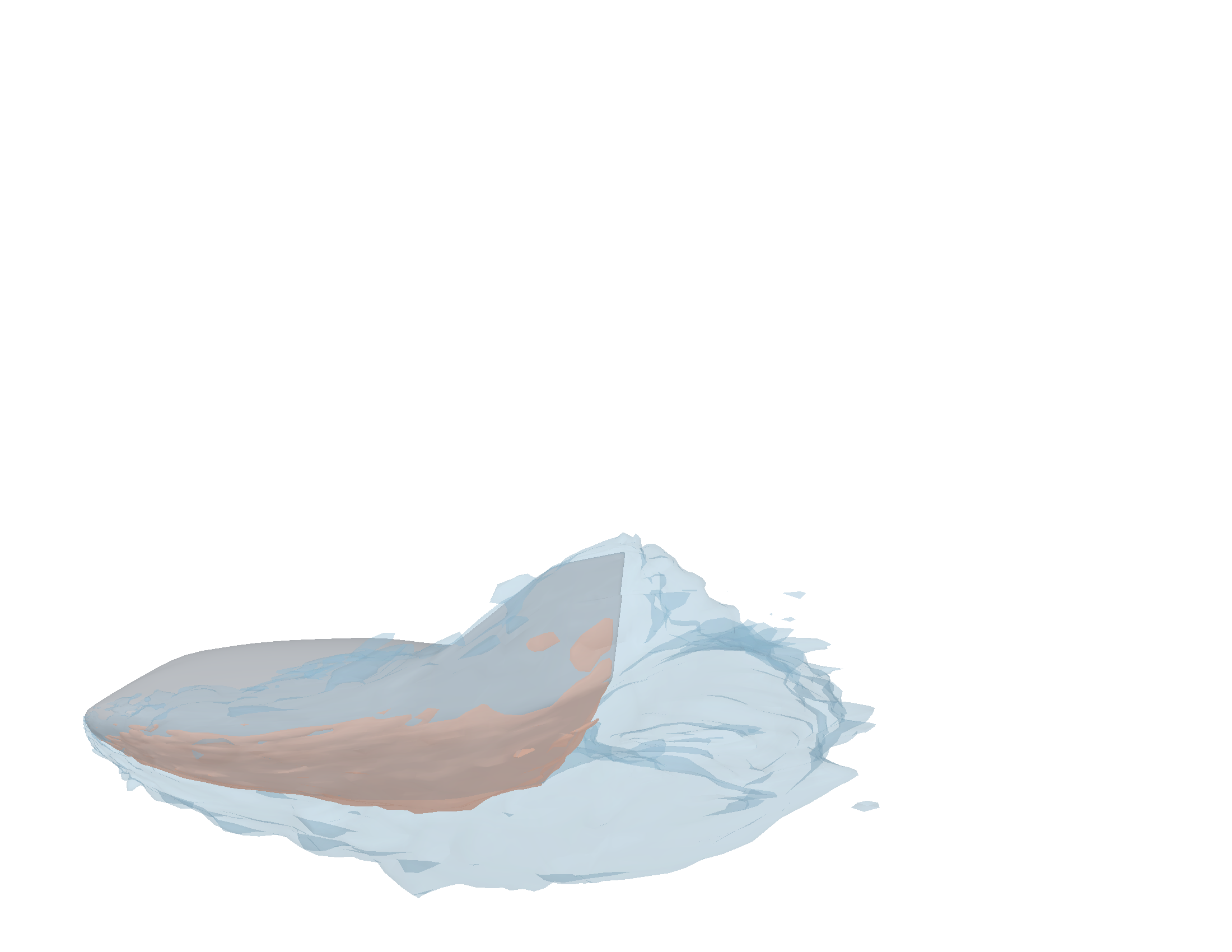}}\quad
\subcaptionbox{DIG, $Kn=0.02$}{\includegraphics[width=.4\linewidth]{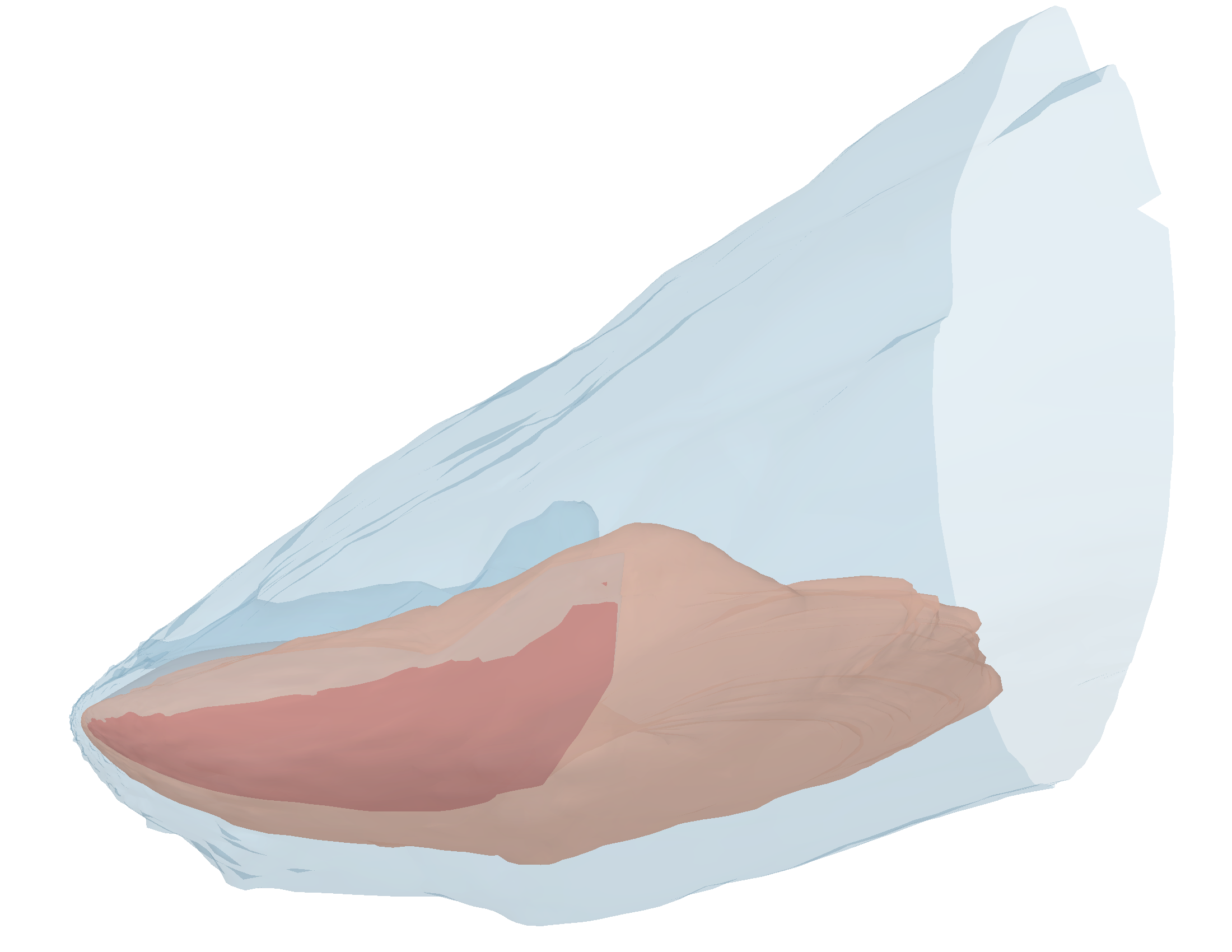}}\par\medskip
\subcaptionbox{Colored SPARTA and black DIG contours, $Kn=0.1$\label{fig:x38-ne-comparison}}{\includegraphics[width=.4\linewidth]{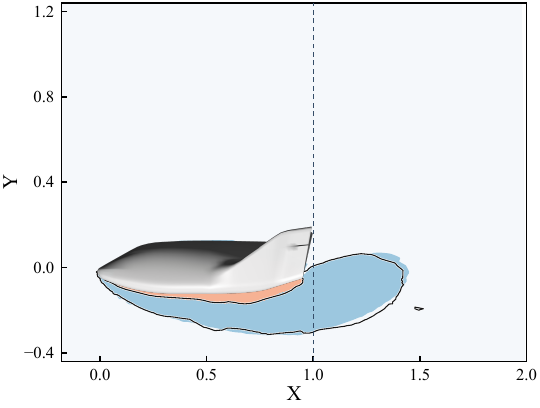}}\quad
\subcaptionbox{DIG, $Kn=0.02$}{\includegraphics[width=.4\linewidth]{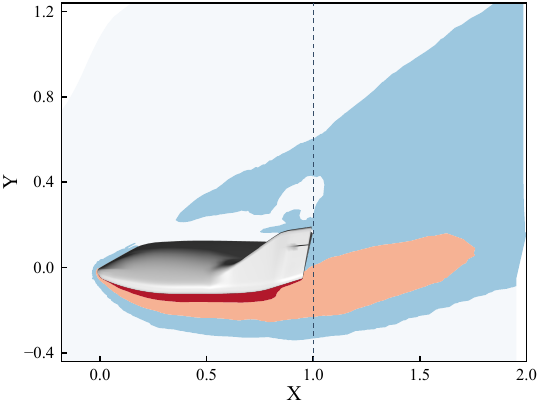}}
\caption{Electron number density around the X-38 vehicle at $Ma=40$. The top row shows 3D isosurfaces and the bottom row shows the distributions in the $Z=0$ plane. }
\label{fig:x38-electrons}
\end{figure}

The effect of $Kn$ on ionization is particularly pronounced at $Kn=0.02$. As shown in Fig.~\ref{fig:x38-electrons}, a region with $n_e/n_0>2.45\times10^{-3}$ forms along the windward surface. This threshold corresponds to an electron number density of approximately $10^{17}~\mathrm{m}^{-3}$. The region where $n_e/n_0\geq 2.45\times10^{-4}$ extends well into the wake.

\vspace{0.4cm}

\begin{figure}[!th]
\centering
\captionsetup[subfigure]{skip=2pt}
\makebox[.47\linewidth]{\includegraphics[width=.40\linewidth]{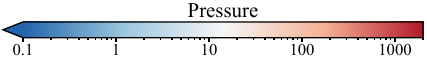}}\quad
\makebox[.47\linewidth]{\includegraphics[width=.40\linewidth]{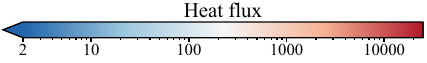}}\par\medskip
\subcaptionbox{$Kn=0.1$}{\includegraphics[width=.23\linewidth]{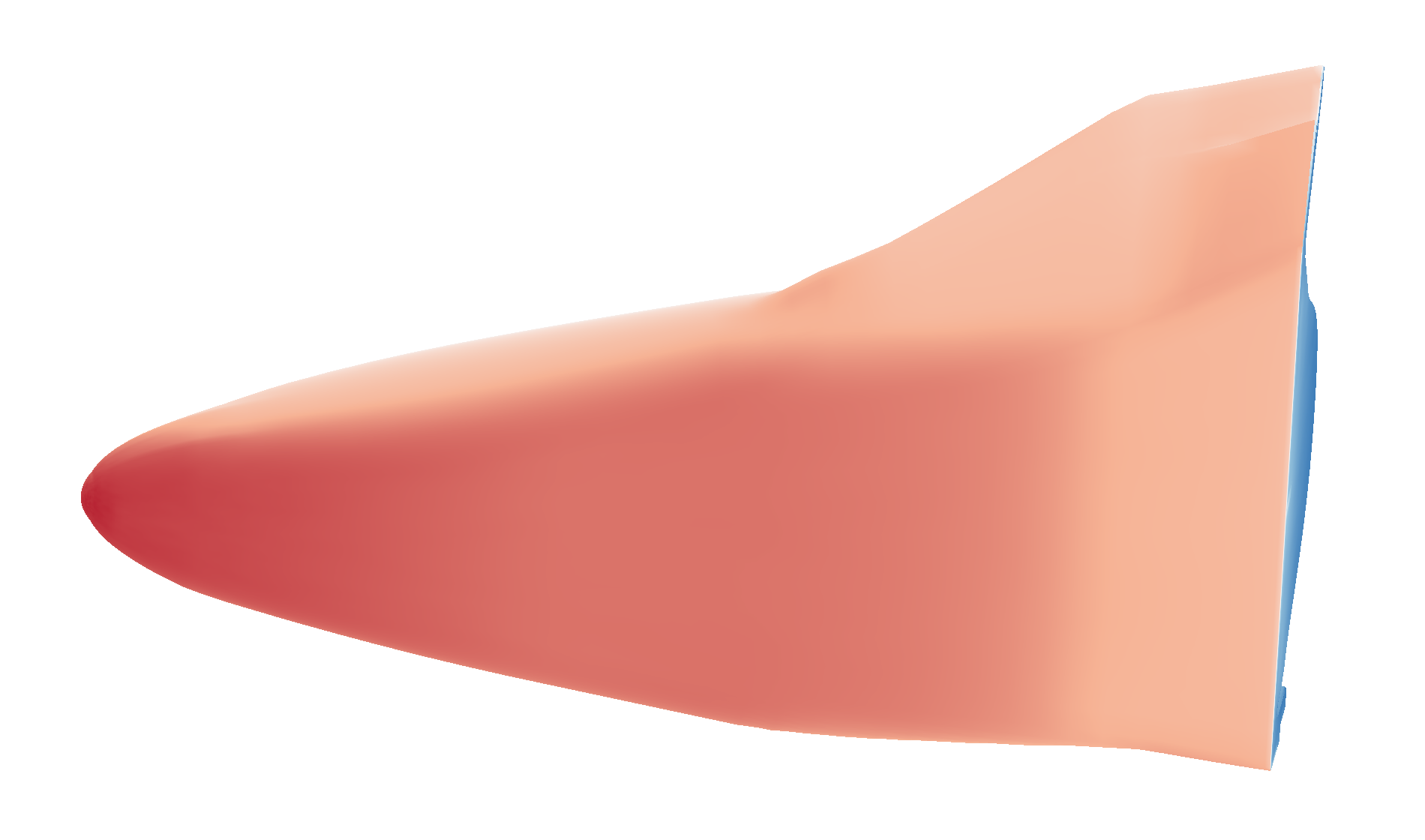}}\hspace{.01\linewidth}%
\subcaptionbox{$Kn=0.02$}{\includegraphics[width=.23\linewidth]{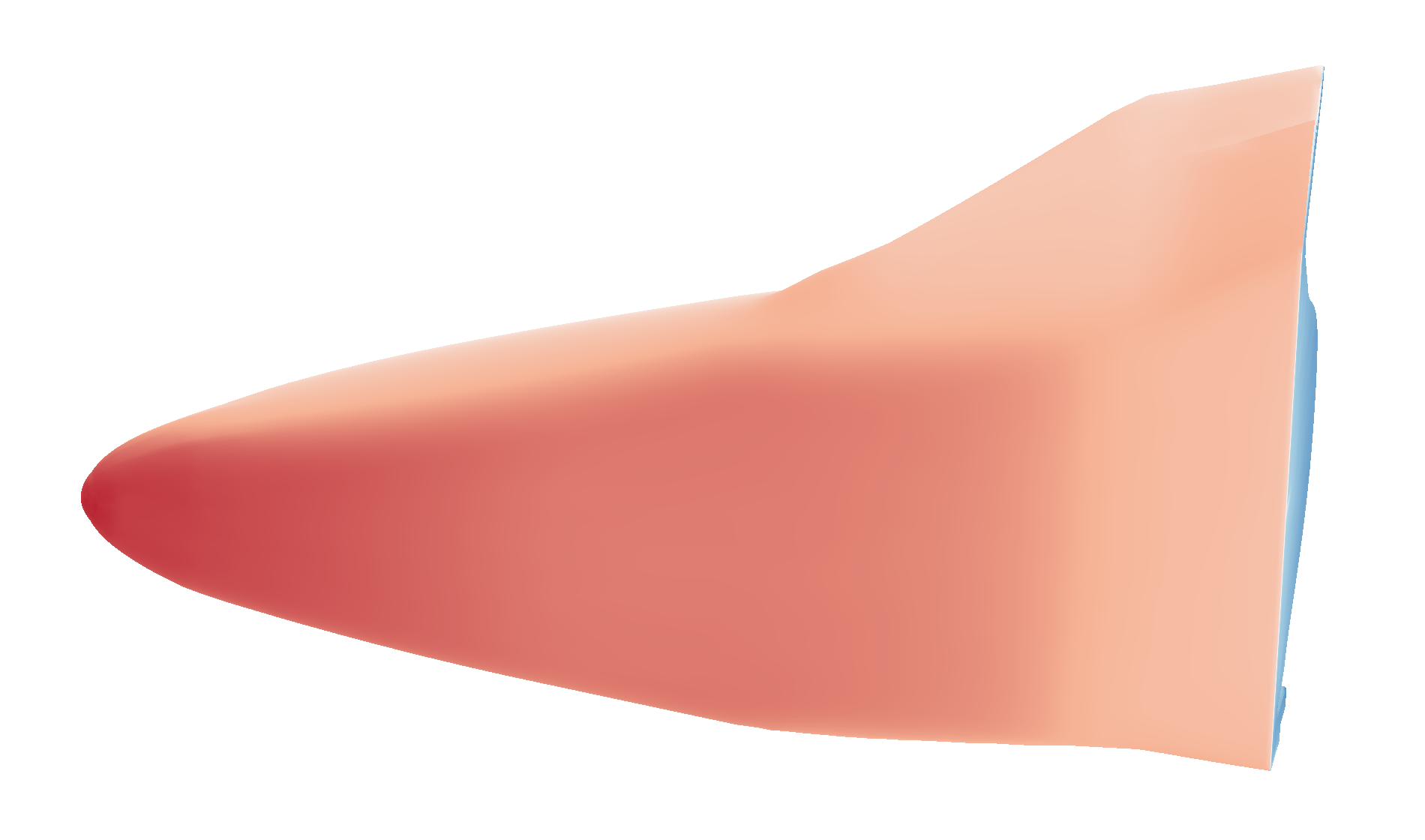}}\quad
\subcaptionbox{$Kn=0.1$}{\includegraphics[width=.23\linewidth]{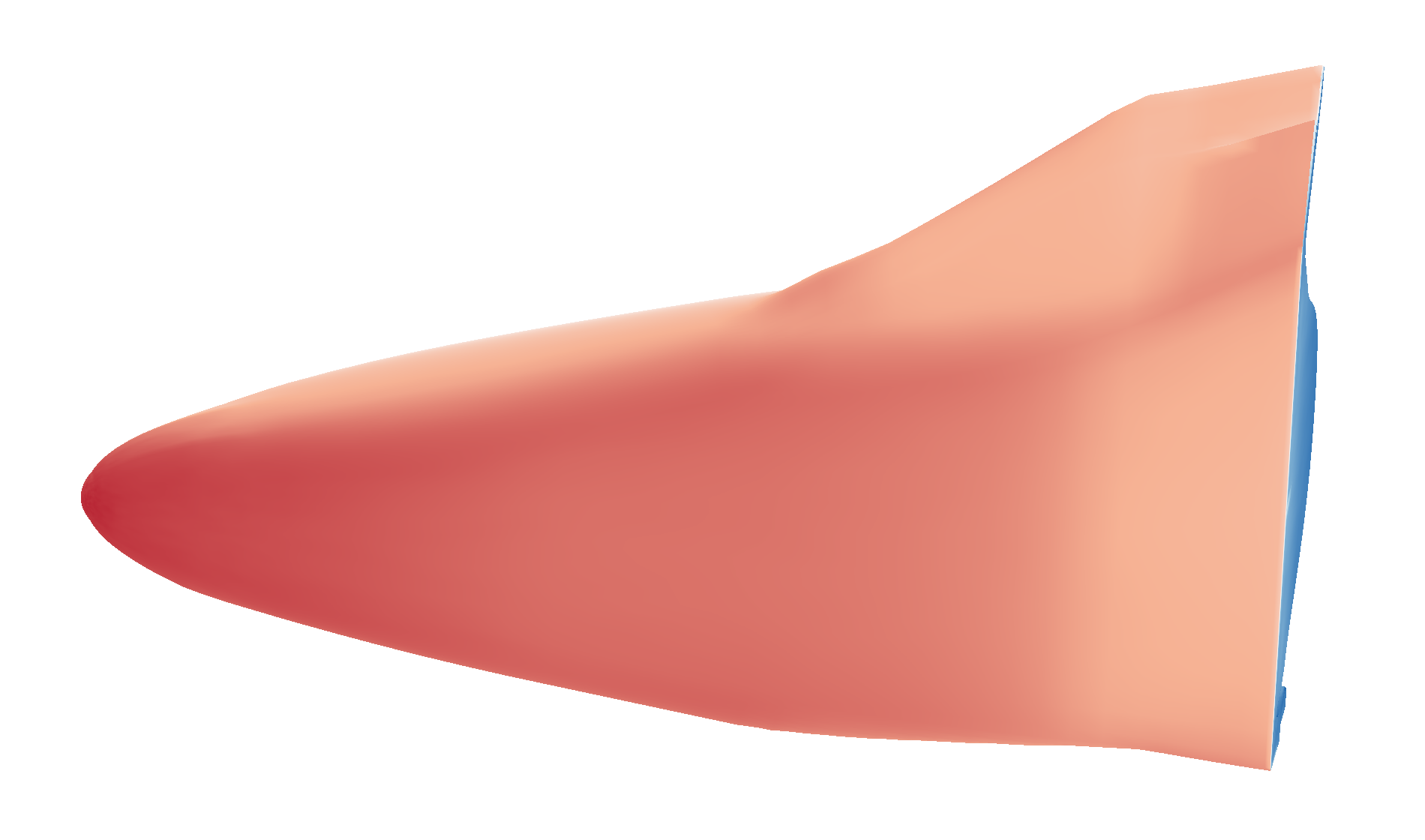}}\hspace{.01\linewidth}%
\subcaptionbox{$Kn=0.02$}{\includegraphics[width=.23\linewidth]{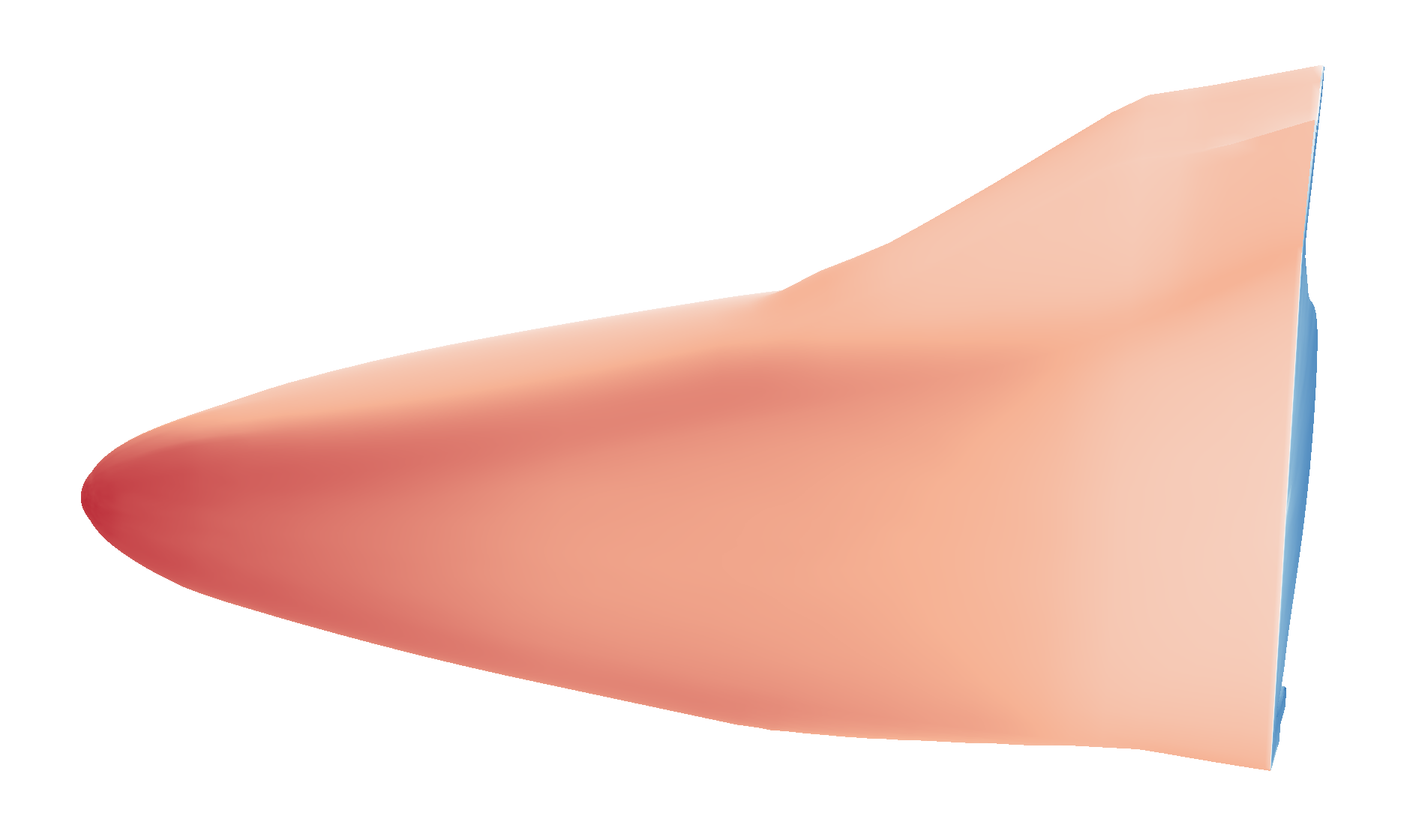}}\par\medskip
\subcaptionbox{$Kn=0.1$}{\includegraphics[width=.23\linewidth]{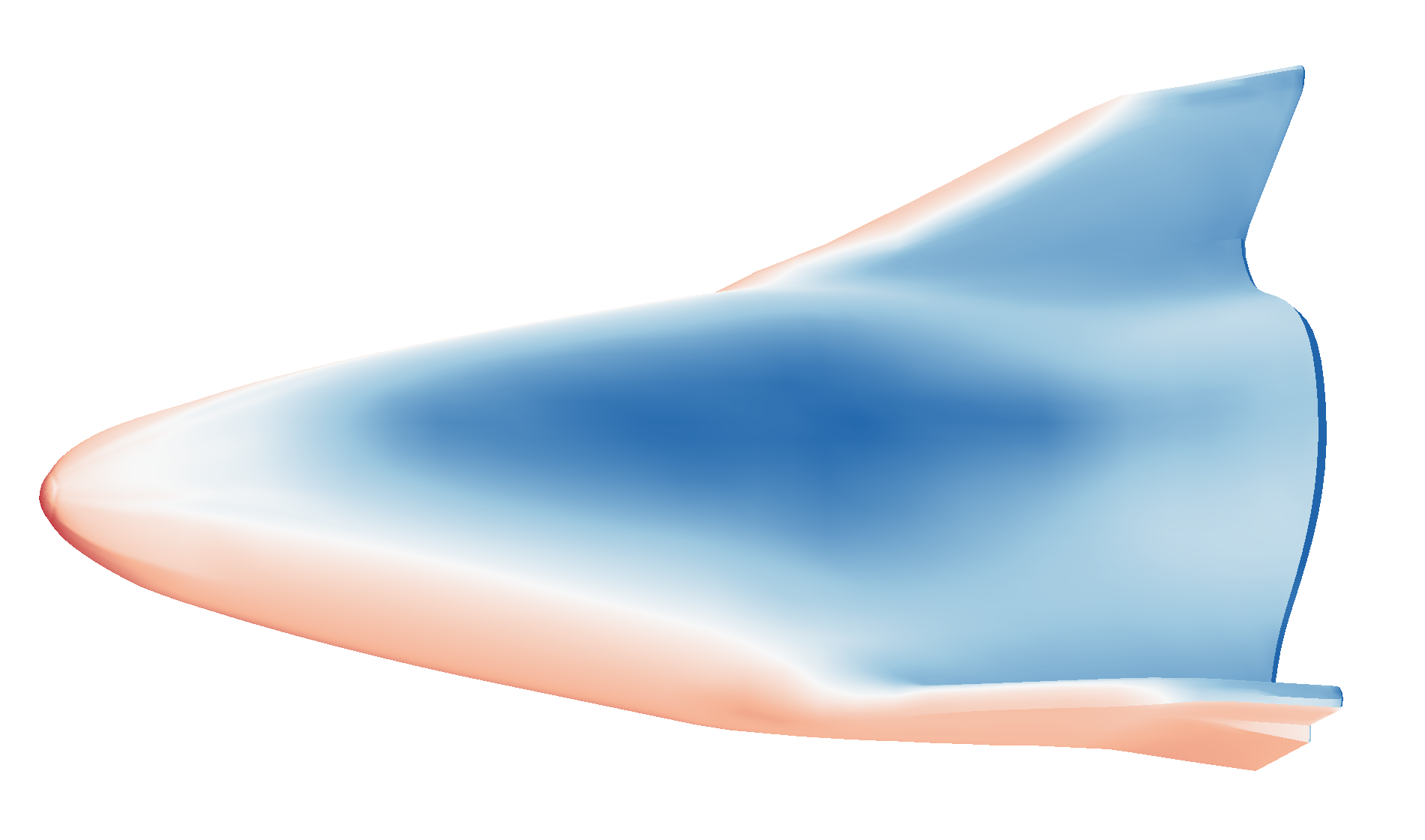}}\hspace{.01\linewidth}%
\subcaptionbox{$Kn=0.02$}{\includegraphics[width=.23\linewidth]{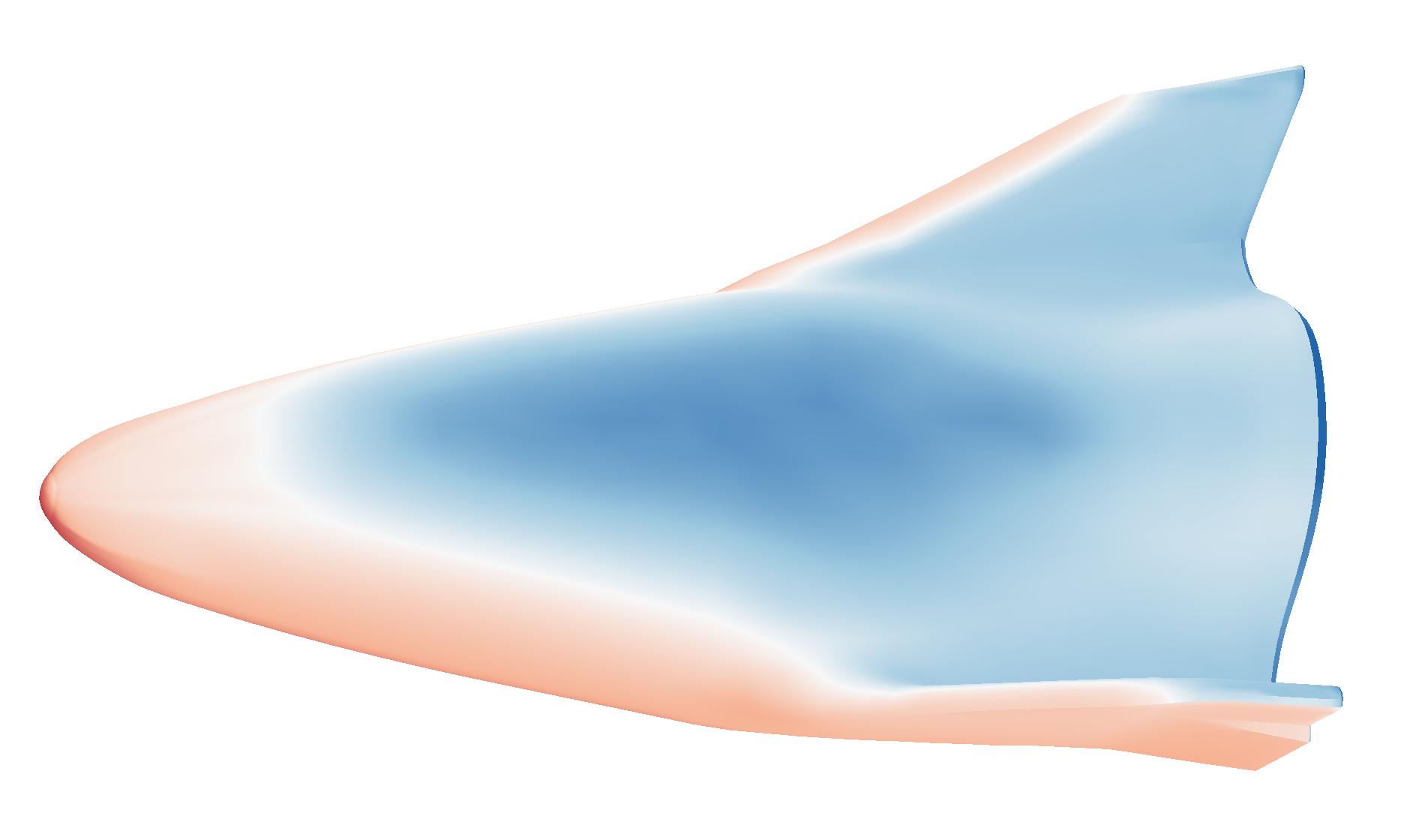}}\quad
\subcaptionbox{$Kn=0.1$}{\includegraphics[width=.23\linewidth]{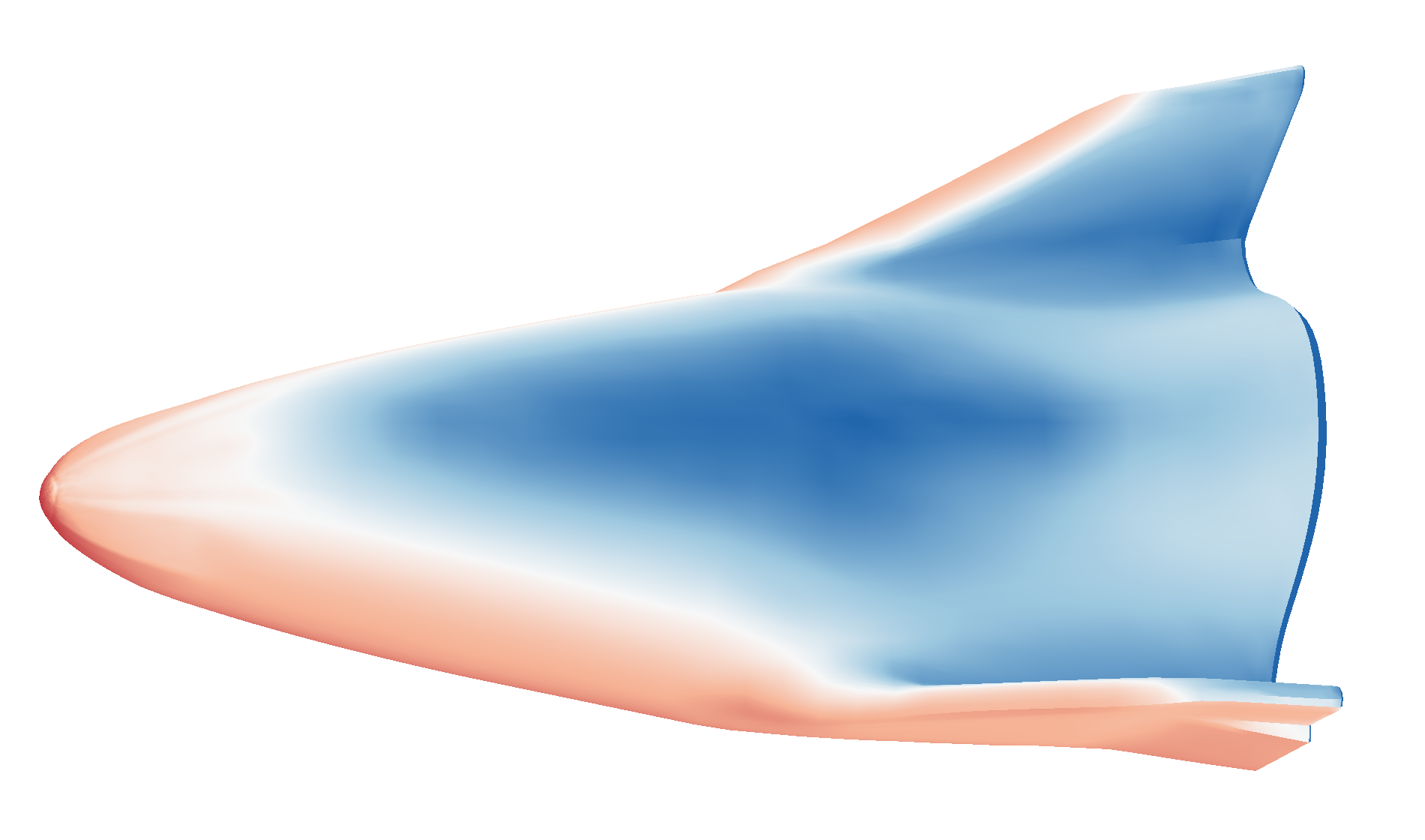}}\hspace{.01\linewidth}%
\subcaptionbox{$Kn=0.02$}{\includegraphics[width=.23\linewidth]{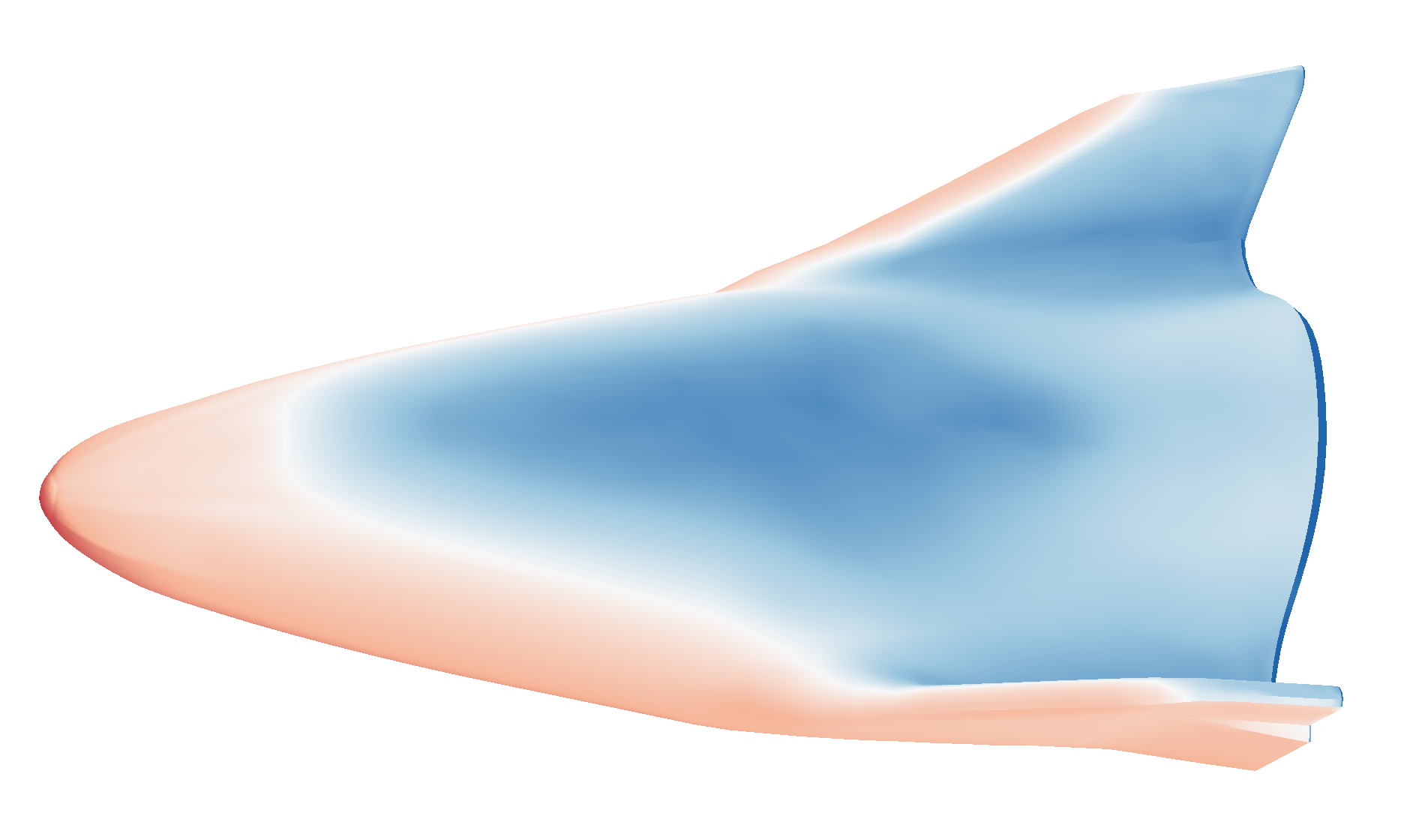}}\par\bigskip
\includegraphics[width=.7\linewidth]{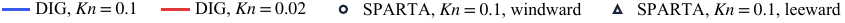}\par\medskip
\subcaptionbox{Pressure at $Z=0$}{\includegraphics[width=.4\linewidth]{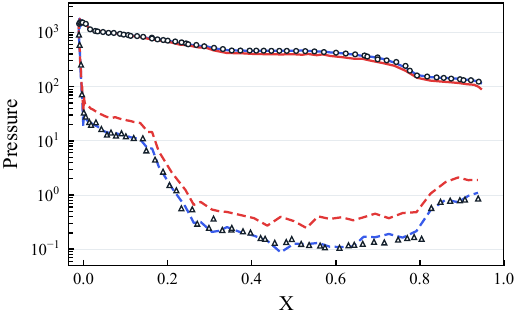}}\quad
\subcaptionbox{Heat flux at $Z=0$}{\includegraphics[width=.4\linewidth]{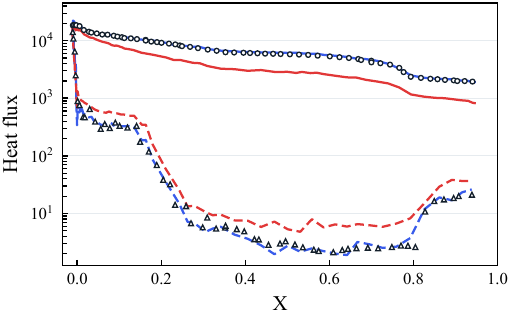}}
\caption{Surface pressure  and total heat flux on the X-38 vehicle at $Ma=40$. }
\label{fig:x38-wall}
\end{figure}

Figure~\ref{fig:x38-wall} shows the surface pressure and total heat flux on the windward and leeward sides of the vehicle. The top and middle rows show DIG results on the windward and leeward surfaces, respectively. The bottom row compares the centerline profiles. Solid and dashed lines denote the windward and leeward sides, respectively. At $Kn=0.1$, the DIG and SPARTA profiles agree well along both centerlines. As $Kn$ decreases to 0.02, the pressure changes relatively little along the windward centerline, whereas the heat flux decreases over most of its length. A similar decrease in the dominant translational heat flux was observed in our previous five-species simulations~\cite{deng2026acta}.

Table~\ref{tab:x38-cost} summarizes the computational costs. At $Kn=0.1$, even with adaptive mesh refinement, SPARTA uses 6.3 times as many cells and 5.2 times as many simulated particles as DIG. With the same physical time step, DIG requires 5,000 steps compared with 58,000 for SPARTA.
The corresponding computational cost decreases from 6204.8 to 613.0 core-hours, yielding a tenfold speedup. It is interesting to note that, as $Kn$ further decreases from 0.1 to 0.02, DIG uses the same grid and the total computational cost increases by only about 20\%, to 737.4 core-hours.

\begin{table}[!h]
  \centering
  \caption{Computational costs for $Ma=40$ flow past the X-38 vehicle.}
  \label{tab:x38-cost}
  \small
  \setlength{\tabcolsep}{2.5pt}
  \begin{tabular}{@{}c c c c c c c c cc cc@{}}
    \hline
    Ma & Kn & Method & $N_{\mathrm{cell}}$ & $N_{\mathrm{particle}}$
       & $W_r$ & Total steps & \shortstack{Total cost\\(core$\cdot$h)}
       & \multicolumn{2}{c}{Transient stage} & \multicolumn{2}{c}{Steady stage} \\
    \cline{9-10}\cline{11-12}
       & & & & & & & & Steps & Core$\cdot$h & Steps & Core$\cdot$h \\
    \hline
    40 & 0.1  & SPARTA & 1,503,571 & 389,818,415 & 0.0001 & 58,000 & 6,204.8 & 18,000 & 1,268.3 & 40,000 & 4,936.5 \\
       &      & DIG    &   238,484 &  74,506,585 & 0.001  &  5,000 &   613.0 &  2,000 &   319.2 &  3,000 &   293.8 \\
    \cline{1-12}
    40 & 0.02 & DIG    &   238,484 &  22,263,223 & 0.001  &  6,000 &   737.4 &  3,000 &   329.9 &  3,000 &   407.5 \\
    \hline
  \end{tabular}
\end{table}

\section{Conclusions}\label{sec:conclusion}

In summary, we have extended the DIG method to weakly ionized hypersonic flows of 11‑species air. The macroscopic synthetic equations have been redesigned to account for ambipolar diffusion, and local quasi-neutrality is enforced during particle adjustment by the pairwise addition or removal of ions and electrons.

The accuracy of DIG has been assessed for Mach 30 flows over a circular cylinder and a sphere. Even with substantially coarser grids in dense flow regions, DIG yields good agreement (in species number densities, temperatures, surface pressure, shear stress, and heat flux) with reference DSMC results obtained using SPARTA with finer grid discretization. Notably, DIG accurately reproduces the electron number density distribution within both the shock layer and the wake.

The efficiency has also been demonstrated. For the 2D flow, DIG reduces the computational cost by a factor of about 8.5--18.3 at $Kn=0.1$ and $0.04$. For the sphere, although the 3D DIG simulation is more expensive than the 2D axisymmetric  SPARTA simulation at $Kn=0.143$, it requires only a third of the latter's computational cost at $Kn=0.0357$. If SPARTA were run in 3D, its computational cost would be substantially higher. %
For 3D flow past the X-38 vehicle at $Ma=40$ and $Kn=0.1$, DIG reproduces the shock structure, electron number density distribution, and surface loads predicted by SPARTA using about one tenth of the core-hours. At $Kn=0.02$, DIG captures the extension of the region of high electron number density into the wake at a computational cost of only 737.4 core-hours. 
These results show that DIG can extend three-dimensional simulations of weakly ionized hypersonic flows to lower Knudsen numbers, where the additional cost of sampling dilute charged species makes conventional DSMC prohibitively expensive.

\bibliography{ref}
\end{document}